\documentclass[sigconf,nonacm,natbib=false]{acmart}

\AtBeginDocument{%
  }

\usepackage{bbm}
\usepackage{algorithm}
\usepackage{algpseudocode}
\usepackage{booktabs}
\usepackage{siunitx}
\usepackage{graphicx}  
\usepackage{xspace}
\usepackage[dvipsnames]{xcolor}

\newcommand{\sbpara}[1]{\smallskip\noindent{\textbf{#1}}}
\newcommand{\bpara}[1]{\vspace{1mm}\noindent{\textbf{#1}}}
\newcommand{\separa}[1]{\smallskip\noindent{\emph{#1}}}

\newcommand{\wdag}{\color{white}{$^\dagger$}}

\newcommand{\RR}{\mathbb{R}}

\newcommand{\abs}[1]{\left\lvert #1 \right\rvert}

\newcommand{\mb}{\textit{MB\xspace}}
\newcommand{\mbs}{\textit{MB-Struct\xspace}}
\newcommand{\mbu}{\textit{MB-Uni\xspace}}
\newcommand{\mbus}{\textit{MB-Uni-Struct\xspace}}

\newcommand{\lfd}{\textit{$\ell_2$-Hard\xspace}}
\newcommand{\lfdP}{\textit{$\ell_2$-Prob\xspace}}
\newcommand{\ltwou}{\textit{$\ell_2$-Uni\xspace}}
\newcommand{\ltwog}{\textit{$\ell_2$-Struct\xspace}}

\newcommand{\fd}{\textit{FD\xspace}}
\newcommand{\clf}{\textit{CLF\xspace}}

\newcommand{\slq}{\textit{SLQ\xspace}}
\newtheorem{problem}{Problem}
\newtheorem{remark}{Remark}[section]

\RequirePackage[
  datamodel=acmdatamodel,
  style=acmnumeric,
  ]{biblatex}

\setcopyright{none}
\begin{document}


\title{Fast Local Graph Clustering via $\ell_1$ Diffusion}


\author{Malika Satayeva}
\affiliation{%
  \institution{KTH Royal Institute of Technology}
  \department{Digital Futures}
  \city{Stockholm}
  \country{Sweden}}

\author{Aristides Gionis}
\affiliation{%
  \institution{KTH Royal Institute of Technology}
  \department{Digital Futures}
  \city{Stockholm}
  \country{Sweden}}

\author{Meher Chaitanya Pindiprolu}
\affiliation{%
  \institution{KTH Royal Institute of Technology}
  \department{Digital Futures} 
  \city{Stockholm}
  \country{Sweden}}

\begin{abstract}
Local graph clustering aims to find the cluster around one or more seed nodes without processing the entire graph. When nodes carry side information, such as attributes, labels, or metadata, existing methods commonly incorporate it by reweighting the graph before running a flow-based diffusion. Such an approach of incorporating side information improves clustering quality, but the diffusion estimation still requires an iterative solver.

We propose a faster alternative that uses a lightweight classifier to estimate node-level cluster-membership scores. Combined with the graph topology, these scores define a prior over which edges are likely to lie within the target cluster. Rather than fixing the edge diffusion strengths, we optimize them jointly with the flow under this prior. Eliminating these strengths yields a weighted $\ell_1$ diffusion whose edge costs define a shortest-path metric. In the single-seed, uniform-capacity setting, the resulting cluster is a metric ball around the seed.

This new characterization yields a simple algorithm: convert the scores into edge lengths and run a dynamically stopped single- or multi-source Dijkstra search until the optimal metric-ball boundary is found. A uniform prior gives a topology-only special case, and exact recovery holds whenever the induced metric separates the target cluster. Across $10$ real-world attributed graphs, our method achieves an average $F_1$ gain of $6.4$ points and an average speedup of $8.9\times$  over cut-based and flow-diffusion baselines.

\end{abstract}



\maketitle

\section{Introduction}
Local graph clustering asks for a cluster around a given seed node, or a small  set of seed nodes, while accessing only a small portion of a large graph~\parencite{andersen2006local,spielman2013local}. Formally, given a graph $G=(V,E)$, a seed $S \subseteq V$, and an unknown target cluster $K \subseteq V$ with $S \subseteq K$, the goal is to recover $K$, or find a set that closely approximates $K$, using computation that is local to the seed. This setting is useful when the full graph is too large to cluster globally, or when the user is interested only in the local region around the seed node(s), as in community search, candidate generation in recommender systems, and semi-supervised learning on graphs \parencite{abbassi2007recommender, andersen2006communities,  eksombatchai2018pixie, gleich2015using, sozio2010community}.

A common approach to finding such local clusters is to ``inject mass'' at the seed and let the mass diffuse through the graph. The resulting scores, indicating the amount of diffused mass resulting at each node, are then rounded into a cluster. Intuitively, a good local cluster is one in which mass can spread easily inside the cluster but has difficulty crossing the boundary.
This intuition underlies several random-walk~\parencite{andersen2006local}, spectral~\parencite{gleich2015using,mahoney2012local,shi2017local}, and flow-based methods~\parencite{fountoulakis2020flow,liu2020strongly, orecchia2014flow,wang2017capacity} for local clustering. Flow-based diffusion methods are especially useful because they connect local clustering to cut improvement: the diffusion process places mass to nodes where the graph is well connected to the seed, and the rounding step converts this mass distribution into a candidate cluster~\parencite{fountoulakis2023flow, liu2020strongly,orecchia2014flow}.

In many applications, the graph also comes with \emph{side information} that is correlated with cluster membership. Examples include node attributes or other metadata. Recent work has shown that such side information can substantially improve local-clustering quality~\parencite{back2024local,yang2023weighted}. A typical strategy is to convert the side information into edge
weights before executing the mass-diffusion process. Here, larger
edge weights are interpreted as allowing mass to flow more easily
through an edge. For example, edges whose endpoints have similar
labels or similar attribute profiles may receive large weights, while
edges that appear less consistent with the target cluster receive
small weights. One then runs a standard weighted flow-diffusion
method on this reweighted graph.

This strategy is simple and often effective, but it leaves two questions
open.  First, it offers no interpretation of what the reweighting does:
although the edge weights determine where
mass can flow more easily, side information is compressed into edge weights by a hand-designed rule;
the diffusion treats these weights as fixed, and there is little
understanding of \emph{why} the combination helps. 

Second, the reweighting does nothing to reduce computational cost: one still runs an iterative flow solver on the reweighted graph; side information, as currently used, improves accuracy but makes the resulting method more inefficient.

This paper takes a different route. Instead of fixing the diffusion
edge weights in advance, we use the side information to construct a
positive prior edge score $\widehat{w}_e>0$ for each edge $e$. A large score indicates strong support that the edge lies within the target cluster, whereas a small score indicates that the edge is less trusted. We then optimize the flow jointly with a per-edge diffusion strength, regularizing each strength according to the prior. Importantly, the prior does not directly fix the final diffusion strength: the optimal strength also depends on the amount of flow routed through the edge, and an unused edge receives zero strength. Thus, a large prior score
makes an edge inexpensive to use, but does not force the solution to
use it. Moreover, the optimal edge diffusion strengths can be
eliminated analytically, reducing the joint problem to a weighted
$\ell_1$ flow-diffusion problem.

A consequence of our approach is that it provides a nice geometric interpretation. As we show in Section~\ref{sec:dual}, the dual problem assigns a nonnegative scalar, which we call a potential, to each node. In the single-seed uniform-capacity setting, an optimal potential is a truncated distance cone centered at the seed: it decreases with shortest-path distance from the seed and becomes zero beyond a certain radius. Consequently, the nodes with positive potential form a metric ball around the seed. The local clustering with side
information thus becomes a geometric recovery problem in this metric.
This perspective also yields a clean recovery guarantee: if every node in the target cluster is closer to the seed than every node outside it, the selected metric ball recovers the target cluster~exactly.

\separa{Contributions.}
Our main contributions are as follows.
\begin{itemize}
    \item We introduce a prior-regularized local flow formulation in which
    the per-edge diffusion strengths are optimized jointly with the flow,
    rather than fixed before diffusion. We prove that this joint problem reduces exactly to a weighted $\ell_1$ flow diffusion, where the side-information prior becomes an edge-length function.

    \item We show that the dual of the weighted $\ell_1$ problem has a
    shortest-path geometry. In the single-seed uniform-capacity setting,
    the cluster induced by an optimal dual solution is exactly a metric ball
    around the seed. We also extend this characterization to multi-seed setting. 

    \item We prove a deterministic recovery guarantee: if the learned metric
    separates the target cluster from the rest of the graph, the selected
    metric ball recovers the cluster exactly.

    \item We provide a broad empirical evaluation on $10$ attributed graph datasets, including ablations and sensitivity analyses. The results show that our metric-ball method consistently improves the accuracy--runtime trade-off over weighted flow-diffusion and strongly local cut-based baselines.
\end{itemize}

The rest of the paper is organized as follows.
Section~\ref{sec:related_work} reviews related work, and Section~\ref{sec:setup} introduces the notation and problem setting. Sections~\ref{sec:formulation}--\ref{sec:recovery} present the formulation, metric-ball algorithm, and recovery guarantee. Section~\ref{sec:experiments} presents the experiments, followed by the discussion in Section~\ref{sec:discussion} and conclusion in Section~\ref{sec:conclusion}.

\section{Related work}\label{sec:related_work}

\sbpara{Local graph clustering.}
Local graph clustering seeks a cluster containing a given seed node, or seed set, without processing the full graph. Early work developed truncated random
walks with running time tied to the output size
\parencite{spielman2013local}, followed by approximate personalized Page\-Rank
(APPR) \parencite{andersen2006local}, which remains a standard local-clustering technique. Other approaches include evolving sets
\parencite{andersen2016almost,andersen2009finding}, heat-kernel Page\-Rank
\parencite{chung2009local}, and local spectral methods
\parencite{mahoney2012local,shi2017local}. 

\bpara{Flow-based and strongly-local methods.}
Flow-based methods provide another major line of work.
\textcite{orecchia2014flow} proposed a local cut-improvement method based on
maximum flow, and \textcite{wang2017capacity} introduced capacity-releasing
diffusion. \textcite{fountoulakis2020flow} developed $p$-norm flow diffusion,
which interpolates between random-walk-like and max-flow-like behavior;
\textcite{chen2022flow} later gave a near-linear-time algorithm for the
$\ell_2$ case. Variational and unifying perspectives were developed by
\textcite{fountoulakis2023flow,fountoulakis2017variational}. Related
extensions include local hyper-flow diffusion
\parencite{chaitanya2026thresholded,fountoulakis2021hyper}, motif-based local
clustering \parencite{yin2017local}, local dense-cluster algorithms
\parencite{macgregor2021local}, and accelerated sparse Page\-Rank methods
\parencite{martinez2023accelerated}.

The closest work to our formulation is by \textcite{liu2020strongly}, who study
strongly local $p$-norm-cut objectives using a nonlinear extension of the
APPR push procedure. In their framework, $p=1$ corresponds to an $s$--$t$ min-cut objective, while their algorithmic
guarantees apply to $p>1$. Our use of $\ell_1$ has a different origin. It
arises by eliminating the edge-strength variables from a prior-regularized
joint flow--strength problem. The resulting dual has a shortest-path
metric-ball structure, allowing the solution to be computed by a
shortest-path search and radius scan rather than an iterative diffusion
solver.

\bpara{Weighted diffusion with side information.}
Weighted Page\-Rank methods use fixed edge weights to guide diffusion
\parencite{xie2015edge,xing2004weighted}. Side information has
been incorporated into local clustering in the same way.
\textcite{yang2023weighted} reweight edges using a Gaussian kernel on node
attributes and prove statistical guarantees under a contextual local random model. \textcite{back2024local} assign weight~$1$ to edges whose endpoints have matching labels and weight~$\varepsilon$ otherwise, then run weighted $\ell_2$ flow diffusion. 
In general, existing methods convert side information into fixed diffusion weights before solving the flow problem. We instead use
it to define a prior over edges and optimize the flow jointly with per-edge
diffusion strengths. Eliminating these strengths yields a weighted $\ell_1$
diffusion whose edge costs define a shortest-path~metric.

\bpara{Clustering with node attributes.}
Beyond the local setting, there is a large literature on global community detection with node attributes~\parencite{yang2013community,zhe2019community}. 

Semi-supervised graph representation methods, such as graph convolutional networks \parencite{kipf2017semi} and GraphSAGE \parencite{hamilton2017inductive}, also combine graph structure with node features or labels. These global methods are not designed for the strongly-local regime considered here. They typically process the full graph, whereas local graph clustering aims to recover only the region around a seed, ideally with running time depending on the size of the output cluster rather than on the size of the entire~graph.
 
\section{Preliminaries and notation}
\label{sec:setup}

We use lowercase Roman letters for scalars, lowercase boldface for vectors, uppercase boldface for matrices, and uppercase Roman for sets. 
We denote $\mathbb{R}_+=[0,\infty)$ and $\mathbb{R}_{++}=(0,\infty)$. 
Vector inequalities hold component\-wise. 

We let $G=(V,E)$ be an undirected graph with $n=|V|$ nodes and $m=|E|$ edges. The local graph clustering problem is to recover an unknown target cluster $K\subseteq V$ from a seed node $s\in K$, or more generally a
seed set $S\subseteq K$, using computation that is local to the seed region.
We fix an \emph{arbitrary orientation} for each edge and let $\mathbf{B}\in\mathbb{R}^{m\times n}$ be the corresponding incidence
matrix: for an edge $e=(u,v)$ oriented from $u$ to $v$, row $e$ has $B_{e,u}=-1$, $B_{e,v}=1$, and zeros elsewhere. A \emph{signed flow} is a vector $\mathbf{f}\in\mathbb{R}^m$, where $f_e>0$ indicates flow along the orientation of $e$, and 
$f_e<0$ flow in the opposite direction. The vector
$\mathbf{B}^{\top}\mathbf{f}\in\mathbb{R}^n$ records the net inflow at each node; this quantity does not depend on the chosen~orientation.

Flow-diffusion methods model local clustering by injecting mass at the seed node(s) and allowing nodes to absorb mass up to a prescribed capacity. Let $\boldsymbol{\delta}\in\mathbb{R}_+^n$ denote the injected source mass and $\mathbf{t}\in\mathbb{R}_+^n$ the node sink capacities. A flow is feasible if
\begin{equation}
    \mathbf{B}^{\top}\mathbf{f}\;\leq\;\mathbf{t}-\boldsymbol{\delta},
    \quad\text{or equivalently}\quad
    \boldsymbol{\delta}+\mathbf{B}^{\top}\mathbf{f}\;\leq\;\mathbf{t}.
    \label{eq:feasibility}
\end{equation}
In words, the mass present at each node after flow routing---injected mass plus net inflow---cannot exceed that node's capacity. For a seed node carrying more mass than its own capacity, the constraint forces the excess mass to flow out into the graph. In the single-seed uniform-capacity setting, we set $t_v=1$, for all $v\in V$, $\delta_s=\theta$, and $\delta_v=0$, for $v\neq s$, where $\theta>0$ is the source mass injected at~$s$; in practice, $\theta$ is set from an estimate of the target cluster size. In the multi-seed setting, each seed $s\in S$ has mass $\delta_s>0$, no mass is
injected outside $S$, and $\theta_S=\sum_{s\in S}\delta_s$ denotes the total source mass.

When side information is available, we summarize it by a prior edge-score vector $\widehat{\mathbf{w}}\in\mathbb{R}_{++}^m$, where
$\widehat{w}_e$ measures how strongly the side information supports routing flow through edge $e$: larger scores indicate edges more likely to lie inside the target cluster, and smaller scores indicate less trusted edges. The construction of these prior edge scores is given in Section~\ref{subsec:prior}.

\section{Prior-regularized flow diffusion}
\label{sec:formulation}

In this section we define the flow problem we consider. Let
$\mathbf{b}:=\mathbf{t}-\boldsymbol{\delta}$, so that feasible flows satisfy $\mathbf{B}^{\top}\mathbf{f}\leq\mathbf{b}$ by
Eq.~\eqref{eq:feasibility}, and let $\widehat{\mathbf{w}}\in\mathbb{R}_{++}^{m}$ denote the prior edge-score vector introduced in Section~\ref{sec:setup}.

\subsection{Joint flow--strength formulation}
\label{sub-sec:joint}

Previous side-information-aware diffusion methods convert the prior into fixed edge weights and then run a standard diffusion on the weighted graph. We instead \emph{treat the per-edge diffusion strength as a variable}.
For each edge $e$, let $w_e\geq 0$ denote this strength. Edge strength
$w_e$ can be viewed as an \emph{electrical conductance}: a larger value $w_e$ makes it
cheaper to route flow through edge~$e$. This should not be confused with
the conductance of a vertex set or cut.

\begin{problem}[Prior-Regularized Diffusion (PRD)]
\label{prob:prd}
Given a graph $G$, a vector $\mathbf{b}\in\mathbb{R}^n$ encoding the
injected source mass and node sink capacities, a prior edge-score vector
$\widehat{\mathbf{w}}\in\mathbb{R}_{++}^m$, and $\rho>0$, compute a flow
$\mathbf{f}\in\mathbb{R}^m$ and diffusion strengths
$\mathbf{w}\in\mathbb{R}_+^m$ solving
\begin{equation}
    \min_{\mathbf{f}\in\mathbb{R}^m,\;
          \mathbf{w}\in\mathbb{R}_+^m}
    \frac{1}{2}\Psi(\mathbf{f},\mathbf{w})
    +\rho\sum_{e=1}^m\frac{w_e}{\widehat w_e},
    \quad\text{subject to}\quad
    \mathbf{B}^{\top}\mathbf{f}\leq\mathbf{b},
    \label{eq:joint}
\end{equation}
where the flow cost is additive over edges, i.e., 
\begin{equation}
    \Psi(\mathbf{f},\mathbf{w}) =
    \sum_{e\in E}\psi(f_e,w_e),
    \;\;
    \psi(f_e,w_e)  =
    \begin{cases}
        \dfrac{f_e^2}{w_e}, & w_e>0, \\[6pt]
        0, & f_e=0,\;w_e=0, \\[2pt]
        +\infty, & f_e\neq 0,\;w_e=0.
    \end{cases}
    \label{eq:psi}
\end{equation}
\end{problem}

The two terms in the objective defined by Eq.~\eqref{eq:joint} balance one another. On an edge carrying flow, $f_e^2/w_e$ decreases as $w_e$ increases, whereas the regularizer charges
for strength at rate $\rho/\widehat w_e$. Thus, large strengths are cheaper on edges with large prior scores.
The boundary convention in
Eq.~\eqref{eq:psi} allows an unused edge to have zero strength, while
preventing nonzero flow through a zero-strength edge. The constraint enforces
the feasibility condition in Eq.~\eqref{eq:feasibility}.

Problem~\ref{prob:prd} is convex. The map
$(f,w)\mapsto f^2/w$, together with the boundary values in
Eq.~\eqref{eq:psi}, is the closed perspective of the convex function
$f\mapsto f^2$ and is therefore jointly convex on
$\mathbb{R}\times\mathbb{R}_+$~\parencite{boyd2004convex}. The remaining objective term is linear, as is the constraint.

\subsection{Reduction to weighted $\ell_1$ diffusion}
\label{subsec:l1-reduction}

We use \emph{weighted $\ell_2$ diffusion} to refer to diffusion problems with a quadratic edge-flow cost, such as $\sum_e f_e^2/w_e$ with fixed
strengths, and \emph{weighted $\ell_1$ diffusion} for the absolute-flow objective $\sum_e c_e|f_e|$ with edge lengths $c_e>0$.
Although Problem~\ref{prob:prd} has twice the number of variables of standard
diffusion, the minimization over the edge strengths can be carried out in closed form. 
Problem~\ref{prob:prd} reduces to a weighted $\ell_1$-diffusion problem, 
which we refer to as \emph{primal}; 
its objective is the weighted $\ell_1$ norm $\|\mathbf{c}\odot\mathbf{f}\|_1$, where $\odot$ is the entry\-wise product, and its dual geometry is studied in Section~\ref{sec:dual}.

\begin{theorem}[Exact weighted $\ell_1$ reduction]
\label{thm:reduction}
Assume $\widehat{\mathbf{w}}\in\mathbb{R}^m_{++}$ and $\rho>0$. The PRD problem (Problem~\ref{prob:prd}) is equivalent to
\begin{equation}
    \min_{\mathbf{f}\in\mathbb{R}^m}
    \sum_{e\in E} c_e |f_e|, 
    ~\text{ subject to }~
    \mathbf{B}^\top \mathbf{f} \leq \mathbf{b},
    ~\text{ where }~
    c_e = \sqrt{\frac{2\rho}{\widehat w_e}}.
    \label{eq:l1-flow}
\end{equation}
Moreover, if \; $\mathbf{f}^\star$ solves Problem~\eqref{eq:l1-flow},
then an optimal diffusion strength~is
\begin{equation}
    w^\star_e
    =
    |f^\star_e|
    \sqrt{\frac{\widehat w_e}{2\rho}}.
    \label{eq:opt-strength}
\end{equation}
\end{theorem}

\begin{proof}
The proof of Theorem~\ref{thm:reduction} is given in Appendix~\ref{proof:l1-reduction}.
\end{proof}

\begin{remark}[The choice of $\rho$]
The parameter $\rho$ scales all edge lengths by the same factor $\sqrt{2\rho}$. This does not change the optimal flow or the returned ball, so we set $\rho = 1/2$, which gives $c_e = \widehat{w}_e^{-1/2}$. For the same reason, we omit any global scale on the edge lengths.
\label{rem:rho}
\end{remark}

\subsection{Prior edge scores}
\label{subsec:prior}

The reduction only requires a positive prior score on each edge. Such
scores can come from noisy labels, node attributes, or a classifier. 
In our experiments
(Section~\ref{sec:experiments}), a logistic regression is trained on a
small local training set sampled around the seed, and outputs a
probability $\pi_u\in[0,1]$ that node $u$ belongs to the target class.

\separa{Probability prior.}
Given classifier probabilities $\pi_u$, we define, for each edge
$(u,v)\in E$,
\begin{equation}
    \widehat w^{\,\mathrm{prob}}_{uv}
    =
    \varepsilon
    +
    (1-\varepsilon)\pi_u\pi_v,
    \label{eq:prob-prior}
\end{equation}
where $\varepsilon\in(0,1]$ is a robustness floor. This score lies in
$[\varepsilon,1]$: it is close to $1$ when both endpoints are likely to
belong to the target class, and close to $\varepsilon$ when at least
one endpoint is unlikely to. The floor keeps all prior scores positive,
hence all edge lengths finite, which guards against confidently wrong
classifier outputs disconnecting the target cluster.

\subsection{From prior scores to edge lengths}
\label{sub-sec:prior-lengths}

Theorem~\ref{thm:reduction} converts a prior score into an edge length: with the normalization of Remark~\ref{rem:rho} we have $c_e=\widehat w_e^{-1/2}$, so large prior scores produce short edges and small prior scores produce long edges. 
Applied to the probability prior from Eq.~\eqref{eq:prob-prior}, the exact length implied by the joint formulation is
$(\widehat w^{\,\mathrm{prob}}_{uv})^{-1/2}$.
In the experiments we also tune how sharply differences in prior score translate into differences in length, using the following length
\begin{equation}
    c^{\mathrm{prob}}_{uv}
    =
    \bigl(\widehat w^{\,\mathrm{prob}}_{uv}\bigr)^{-\beta},
    \label{eq:shaped-length}
\end{equation}
where $\beta>0$ is a sharpness parameter; the exact length is the case $\beta=\tfrac12$. A global scale is omitted as explained in Remark~\ref{rem:rho}.

For any fixed positive lengths $c^{\mathrm{prob}}_{uv}$, the problem is still a weight\-ed $\ell_1$ diffusion with the same metric-ball geometry: changing $\beta$ changes the learned metric, not the algorithm. Equivalently, $c^{\mathrm{prob}}_{uv}$ is the exact length induced by the \emph{effective prior}
\begin{align*}
    \widetilde w^{\,\mathrm{eff}}_{uv} = \bigl(c^{\mathrm{prob}}_{uv}\bigr)^{-2}
    = \bigl(\widehat w^{\,\mathrm{prob}}_{uv}\bigr)^{2\beta},
    \label{eq:effective-prior}
\end{align*}
so $\beta$ sharpens or flattens the prior rather than modifying the
method. The exponent $\beta=\tfrac12$ is the value derived from  Problem~\ref{prob:prd}; Appendix~\ref{app:general-objective} shows that a broader
family of strength regularizers derives exponents $\beta\in[\tfrac12,1)$, and we treat larger values as additional empirical sharpening of the prior, as studied in Appendix~\ref{app:hp-sensitivity}.

\section{Dual geometry and algorithms} 
\label{sec:dual}

The weighted $\ell_1$ reduction in Section~\ref{subsec:l1-reduction} turns the
joint flow--edge-strength problem into the primal problem
\begin{equation*}
    \min_{\mathbf{f}\in\mathbb{R}^m} \sum_{e\in E} c_e |f_e|\,,   \text{ subject to }  \mathbf{B}^\top \mathbf{f} \leq \mathbf{b}.
\end{equation*}
We now show that this problem has a simple geometric dual. The dual problem assigns to each node $v$ a nonnegative potential~$x_v$, constrained so that the
potential difference across an edge never exceeds the cost of moving mass
across it. This single constraint turns the edge costs into edge
lengths, and feasible dual variables into node potentials that are Lipschitz with respect to the shortest-path metric induced by these lengths. This is the key step that leads to the metric-ball algorithm.

\begin{theorem}[Dual of weighted $\ell_1$ flow diffusion]
\label{thm:dual}
Assume the feasible set of Problem~\ref{prob:prd} has a strict interior point; that is, there exists
flow $\bar{\mathbf{f}}\in\mathbb{R}^m$ such that
$\mathbf{B}^\top \bar{\mathbf{f}} < \mathbf{b}$. Then the primal weighted
$\ell_1$-diffusion problem defined in Eq.~\eqref{eq:l1-flow} has zero duality gap, and its
dual~is
\begin{equation}
    \max_{\mathbf{x}\in\mathbb{R}^n}
    (\boldsymbol{\delta}-\mathbf{t})^\top \mathbf{x}
    ~\text{ subject to }~
    \mathbf{x}\geq \mathbf{0}
    \text{ and }~     |(\mathbf{B}\mathbf{x})_e| \leq c_e, \text{ for all } e\in E .
    \label{eq:dual}
\end{equation}

Equivalently, for every edge $\{u,v\}\in E$, it is
\begin{equation}
    |x_u-x_v|\leq c_{uv}.
    \label{eq:lipschitz-edge}
\end{equation}
\end{theorem}

\begin{proof}
The proof of Theorem~\ref{thm:dual} is given in Appendix~\ref{app:proof-dual-geometry}.
\end{proof}

\smallskip
The dual objective rewards potential where mass is injected and charges for it where capacity sits: the coefficient of $x_v$ is $\delta_v-t_v$, which is positive only at seed nodes carrying more mass than their own capacity. The dual therefore raises the potential of the seed region while keeping it low elsewhere, and the constraint~\eqref{eq:lipschitz-edge} limits how fast the potential can fall as one moves away from the seed: by at most $c_{uv}$ per edge. Thus, $c_{uv}$ acts as the length of edge $\{u,v\}$.

Define the shortest-path distance induced by these edge lengths:
\begin{equation}
    d_c(u,v) :=  \min_{P:u\leadsto v}  \sum_{e\in P} c_e,
\label{eq:shortest-path-distance}
\end{equation}
where the minimum is over undirected paths from $u$ to $v$. If no such path
exists, we set $d_c(u,v)=+\infty$. Since the edge lengths are positive,
$d_c$ is a shortest-path metric on each connected component.

By telescoping the edge-wise constraint~\eqref{eq:lipschitz-edge} along any
path from $u$ to $v$, every dual-feasible potential satisfies
\begin{equation*}
    |x_u-x_v| \leq  d_c(u,v)\,,  \text{ for all } u,v\in V.
\end{equation*}
Conversely, any nonnegative potential that is $1$-Lipschitz with respect to
$d_c$ is dual-feasible, since $d_c(u,v)\leq c_{uv}$ for every edge
$\{u,v\}\in E$. The dual feasible set is therefore exactly the set of
nonnegative potentials that are $1$-Lipschitz in the prior-induced
shortest-path metric. In the next subsection, this Lipschitz geometry yields a closed-form optimal potential in the single-seed setting.

\subsection{Single-seed metric-ball characterization}

We now consider the single-seed uniform-capacity setting, described as follows:
\begin{equation}
\label{eq:single-seed-setting}
    t_i=1\ \text{ for all } i\in V,
    ~
    \delta_s=\theta,
    \text{ and }
    \delta_i=0 \text{ for all }  i\neq s, 
\end{equation}
where $s\in V$ is the seed node.
Then $(\boldsymbol{\delta}-\mathbf{t})^\top \mathbf{x} = (\theta-1)x_s - \sum_{i\ne s} x_i$, and the dual problem~\eqref{eq:dual} becomes:
\begin{equation}
\label{eq:single-seed-dual-objective}
\max_{{\mathbf{x}\ge \mathbf{0}}}\ (\theta-1)x_s - \sum_{i\ne s} x_i
\text{ such that } \abs{x_u-x_v}\le c_{uv}\  \text{ for all } \{u,v\}\in E.
\end{equation}

Fix the potential at the seed to $x_s=t\geq 0$, and define
\begin{equation}
    x_v^{(t)}= \max\{0,\ t-d_c(s,v)\}.
\label{eq:truncated-cone}
\end{equation}
This is a truncated distance cone centered at the seed~$s$.

\begin{lemma}[Distance lower bound]
\label{lem:distance-lb}
Let $\mathbf{x}$ be feasible for the problem defined in Eq.~\eqref{eq:single-seed-dual-objective}. Then for any node $v\in V$, it is
\begin{equation}
\label{eq:distance-lb}
x_v \ \ge\ \max\{0,\ x_s - d_c(s,v)\}.
\end{equation}
\end{lemma}

\begin{proof}
The proof of Lemma~\ref{lem:distance-lb} is given in Appendix~\ref{proof:distance-lb}.
\end{proof}

\separa{Truncated distance cones are feasible and optimal at fixed $x_s$.}

\begin{lemma}[Cone feasibility]
\label{lem:cone-feasible}
For any $t\ge 0$, the vector $\mathbf{x}^{(t)}$ defined in Eq.~\eqref{eq:truncated-cone} is feasible for Problem~\eqref{eq:single-seed-dual-objective} and satisfies ${x}^{(t)}_s={t}$.
\end{lemma}

\begin{proof}
The proof of Lemma~\ref{lem:cone-feasible} is given in Appendix~\ref{proof:cone-feasible}.
\end{proof}

\begin{lemma}[Cone is pointwise minimal at fixed $x_s=t$]
\label{lem:cone-min}
Let $\mathbf{x}$ be feasible for Problem~\eqref{eq:single-seed-dual-objective} with $x_s=t$. Then $x_v \ge x^{(t)}_v$ for all $v$.
\end{lemma}

\begin{proof}
Apply Lemma~\ref{lem:distance-lb} with $x_s=t$.
\end{proof}

\separa{Interpretation.} Nodes close to $s$ in the learned metric get high potential and the potential decreases linearly with metric distance. Beyond a radius $t$, the potential becomes $0$. 

\separa{One-dimensional reduction and the induced cluster as a metric ball.}
For all $t\geq 0$, we define
\begin{equation}
\label{eq:g-def}
g(t) := (\theta-1)t - \sum_{v\ne s} \max\{0,\ t - d_c(s,v)\}.
\end{equation}

Equivalently, including the seed in the sum with $d_c(s,s)=0$,
\begin{equation}
g(t) = \theta t - \sum_{v\in V}\max\{0,\ t-d_c(s,v)\}.
\label{eq:g-single-including-seed}
\end{equation}

Additionally, we define the metric ball
\begin{equation}
\label{eq:ball}
B(t) := \{v\in V: d_c(s,v)<t\}.
\end{equation}

Note that $x^{(t)}_v>0$ if and only if $v\in B(t)$. 

\begin{theorem}
\label{thm:single-seed-metric-ball}
Assume the single-seed uniform-capacity setting and suppose $g$ is bounded from above. Then the optimal dual value equals
$\max_{t\geq0} g(t)$. Moreover, if $t^\star\in\arg\max_{t\geq0}g(t)$, then $x^{(t^\star)}$ is dual-optimal, and its positive support is the strict metric ball
$\widehat C := \{v: x^{(t^\star)}_v>0\} = B(t^\star)$,

\end{theorem}

\begin{proof}
The proof of Theorem~\ref{thm:single-seed-metric-ball} is given in Appendix~\ref{proof:single-seed-metric-ball}.
\end{proof}

When the maximizer is not unique, we let $t^\star$ denote the smallest maximizing breakpoint and define the cluster returned by the $\ell_1$ diffusion as
$$
 \widehat C = \{v\in V:x_v^{(t^\star)}>0\}  =  B(t^\star).
$$

Theorem~\ref{thm:single-seed-metric-ball} shows that the single-seed solution can be obtained by computing shortest-path distances from the seed and returning the strict metric ball associated with the smallest maximizing breakpoint.

\subsection{Multi-seed extension}
\label{subsec:multi-seed}

We now extend the metric-ball characterization to a seed set $S\subseteq K$. Each seed $s\in S$ receives an injection of mass $\delta_s>0$, and the total source mass~is
$\theta_S=\sum_{s\in S}\delta_s$.

We assume a tied-seed formulation, that is, we constrain the potentials of all seeds to have the same value. Equivalently, the seed set is treated as one contracted source region. This formulation preserves a single-radius metric-ball structure. Fix a common potential value $t\geq 0$ for all seeds, and impose 
\[
x_s=t \text{ for all } s\in S.
\]

Let $\mathbf{x}$ be any feasible dual potential satisfying these constraints. By the edge-wise Lipschitz constraints, the same shortest-path argument used in the single-seed case gives, for every seed $s\in S$ and every node $v\in V$, it is
\[
x_v \geq t-d_c(s,v).
\]
Since this holds for all seeds, we may take the maximum over $s\in S$:
\[
x_v \geq \max_{s\in S}\{t-d_c(s,v)\}.
\]
Because all seeds share the same potential value $t$, it is
\[
\max_{s\in S}\{t-d_c(s,v)\} = t-\min_{s\in S}d_c(s,v).
\]
We define the seed-set distance
\begin{equation}
d_c(S,v) := \min_{s\in S}d_c(s,v).
\label{eq:seed-set-distance}
\end{equation}
We define the strict seed-set metric ball of radius $t$ by
\[ B_S(t):=\{v\in V:d_c(S,v)<t\}. \]
By the definition of $d_c(S,v)$,
\[ B_S(t) = \bigcup_{s\in S} \{v\in V:d_c(s,v)<t\}. \]
Thus, $B_S(t)$ is the union of equal-radius strict metric balls centered at the seeds.

Then every feasible tied-seed potential satisfies
\[
x_v \geq t-d_c(S,v).
\]
Combining this with $x_v\geq0$ gives the lower bound
\[
x_v
\geq
\max\{0,t-d_c(S,v)\}.
\]
Thus, the pointwise-minimal feasible potential at the common
seed-potential value $t$ is 
\begin{equation}
x_v^{(t)} = \max\{0,t-d_c(S,v)\}.
\label{eq:multi-seed-cone}
\end{equation}
This is exactly the single-seed truncated cone with the single-source distance $d_c(s,v)$ replaced by the seed-set distance $d_c(S,v)$. The distance $d_c(S,\cdot)$ is computed by multi-source Dijkstra initialized with distance zero at every seed in $S$.
With uniform sink capacities $t_i=1$, the tied-seed dual objective becomes
\[
\sum_{s\in S}(\delta_s-1)t-\sum_{v\notin S}x_v.
\]
Substituting the minimal potential from Eq.~\eqref{eq:multi-seed-cone} gives the one-dimensional objective
\begin{align}
g_S(t) := (\theta_S - |S|)\; t- \sum_{v\notin S}\max\{0,t-d_c(S,v)\} \label{eq:g-multi} \\
=  \theta_S t- \sum_{v\in V}\max\{0,t-d_c(S,v)\} \notag
\end{align}
For $S=\{s\}$, Eq.~\eqref{eq:g-multi} reduces to the equivalent single-seed objectives in Eqs.~\eqref{eq:g-def} and ~\eqref{eq:g-single-including-seed}.

\begin{theorem}[Multi-seed metric ball]
\label{thm:multi-seed-metric-ball}
In the tied-seed uniform-capacity formulation, suppose that $g_S$ is bounded from above. Then the optimal value of the tied dual problem is $\max_{t\geq0} g_S(t)$. For any maximizer $t^\star$, the induced support is the strict seed-set metric ball
\[
\widehat C = B_S(t^\star) = \{v\in V:\ d_c(S,v)<t^\star\}.
\]
\end{theorem}

\begin{proof}
The proof of Theorem~\ref{thm:multi-seed-metric-ball} is given in Appendix~\ref{proof:multi-seed-metric-ball}.
\end{proof}

\subsection{Algorithms}
\label{sec:algs}

The seed-set metric-ball characterization gives a unified algorithm for the single-seed and tied multi-seed settings. We write $S$ for the seed set, $\theta$ for the total source mass, and $d(v):=d_c(S,v)$. The single-seed case is obtained by taking $S=\{s\}$.

\begin{lemma}[Radius optimality condition]
\label{lemma:breakpoint-optim}
 Let $N_{<}(t)=|\{v:d(v)<t\}| $ and $\; N_{\le}(t)=|\{v:d(v)\le t\}|$. Then, a break\-point~$t$ max\-i\-mi\-zes Eq.~\eqref{eq:g-multi} if and only if $N_{<}(t)\le \theta\le N_{\le}(t)$. Moreover, $t$ is the smallest maximizing break\-point if and only if $N_{<}(t)<\theta\le N_{\le}(t)$.
 \end{lemma}

 \begin{proof}
The proof of Lemma~\ref{lemma:breakpoint-optim} is given in Appendix~\ref{proof:breakpoint-optim}.
 \end{proof}

A direct implementation computes all shortest-path distances from the seed set and then scans the distance breakpoints to maximize the one-dimensional objective in Eq.~(\ref{eq:g-multi}). Computing all distances is unnecessary: we can check the condition in Lemma~\ref{lemma:breakpoint-optim} during Dijkstra's search and stop once the complete boundary-distance group has been settled.

\begin{proposition}[Monotone settling order]
\label{prop:dijkstra-order}
Multi-source Dijkstra settles vertices in non-decreasing order of their shortest-path distance from the seed set $S$.
\end{proposition}

\begin{proof}
The proof of Proposition~\ref{prop:dijkstra-order} is given in Appendix~\ref{proof:dijkstra-order}.
\end{proof}

After a complete distance group at value $t$ has been settled, the algorithm ensures both $N_{<}(t)$ and $N_{\leq}(t)$ and can check the condition in Lemma~\ref{lemma:breakpoint-optim}. The resulting procedure is given in Algorithm~\ref{alg:dynamic}.

\begin{algorithm}[t]
\caption{Dynamically stopped $\ell_1$ metric-ball diffusion}
\label{alg:dynamic}
\begin{algorithmic}[1]
\Require Graph $G=(V,E)$, seed set $S$, positive edge lengths $c:E\rightarrow\mathbb{R}_{++}$, and estimated cluster size $\hat k$.
\Ensure Cluster $\widehat C$
\State $\theta\gets\hat k+0.5$ \Comment {source mass; any $\theta\in(\hat k,\hat k+1)$ is equivalent}
\If{$\theta\leq |S|$}
\State \Return $\emptyset$
\EndIf

\State Initialize multi-source Dijkstra with distance zero at every
seed
\State $\widehat C\gets\emptyset$ and $q\gets 0$

\While{the priority queue is nonempty}
\State Let $t$ be the smallest valid distance in the queue
\State Settle the complete distance group
$H=\{v:d_c(S,v)=t\}$
\If{$q<\theta\leq q+|H|$}
\State \Return $\widehat C$
\EndIf
\State $\widehat C\gets\widehat C\cup H$
\State $q\gets q+|H|$
\EndWhile
\end{algorithmic}
\end{algorithm}

\begin{theorem}[Correctness]
\label{thm:dynamic-correctness}
Assume that $\theta$ does not exceed the number of vertices reachable from seed set~$S$. Algorithm~\ref{alg:dynamic} returns
\[
\widehat C=\{v\in V:d_c(S,v)<t^\star\},
\]
where $t^\star$ is the smallest maximizing breakpoint.
\end{theorem}

\begin{proof}
The proof of Theorem~\ref{thm:dynamic-correctness} is given in Appendix~\ref{proof:dynamic-correctness}.
\end{proof}

\separa{Time complexity.}
Dijkstra's algorithm runs in $\mathcal{O}\bigl((|V|+|E|)\log |V|\bigr)$ time with a binary heap and $\mathcal{O}(|V|+|E|)$ memory. The multi-seed case has the same asymptotic complexity, since it changes only the initialization. Our dynamically-stopped version may terminate much earlier depending on $\theta$ and the local shortest-path geometry. Let $V_{\mathrm{set}}$ be the vertices settled up to and including the boundary distance $t^\star$, let $E_{\mathrm{set}}$ be the edges examined while settling them, and let $V_{\mathrm{reach}}$ contain all vertices discovered by the search, including the unsettled frontier. Thus, the running time of our dynamically-stopped Algorithm~\ref{alg:dynamic} is $\mathcal{O}\bigl((|V_{\mathrm{set}}|+|E_{\mathrm{set}}|) \log |V_{\mathrm{reach}}|\bigr)$. At termination, $|V_{\mathrm{set}}|=N_{\leq}(t^\star)$. In our experiments we set $\theta=\hat{k}+0.5$ (the offset $0.5$ keeps $\theta$ between integer values), where $\hat{k}$ is the estimate of the target cluster size. When the boundary distance is unique, the search settles exactly
$\hat{k}+1$ vertices; boundary ties may increase the number settled.

\separa{Choice of $\hat{k}$.}
The parameter $\hat{k}$ is an externally supplied estimate of the target
cluster size and determines the metric-ball boundary. Since the counts in
Lemma~\ref{lemma:breakpoint-optim} are integer-valued, any
$\theta\in(\hat{k},\hat{k}+1)$ gives the same output. When the boundary
distance is unique, the returned ball contains exactly $\hat{k}$ vertices;
distance ties may produce a smaller strict ball because the entire boundary
group is excluded. Underestimating $\hat{k}$ may exclude target nodes,
whereas overestimating it may admit additional boundary nodes. We require
$\theta>|S|$ to avoid the empty-ball case and study robustness to
$\pm25\%$ misspecification in Appendix~\ref{app:size-robustness}.

\section{Recovery by seed-set metric separation}
\label{sec:recovery}

We now give a simple condition for exact recovery. The single-seed case is recovered by taking $S=\{s\}$, in which case $d_c(S,v)=d_c(s,v)$ and $B_S(t)$ is the usual strict metric ball centered at $s$.

\begin{definition}[Seed-set metric separation] 
\label{def:multi-seed-sep} 
Let $K\subseteq V$ be a target cluster and let $S\subseteq K$ be a seed set. Define 
\begin{align*}
R^S_{\mathrm{in}} := \max_{u\in K} d_c(S,u), \; R^S_{\mathrm{out}} := \min_{v\notin K} d_c(S,v), 
\end{align*}
with the convention $\min\emptyset:=+\infty$. 
We say that $K$ is \emph{strictly separated relative to $S$} if 
\[ R^S_{\mathrm{in}}<R^S_{\mathrm{out}}. \] 
In other words, every vertex in $K$ is closer to $S$ than every vertex outside $K$.

\end{definition}

\begin{theorem}[Exact recovery under seed-set metric separation]
\label{thm:multi-seed-metric-sep}
Assume uniform sink capacities and, when $|S|>1$, the tied-seed formulation. Let $k:=\abs{K}$, assume $R^S_{\mathrm{out}}<+\infty$, and define $N^S_{=}(R^S_{\mathrm{out}}) := \bigl| \{v\notin K:d_c(S,v)=R^S_{\mathrm{out}}\} \bigr|$.
If $K$ is strictly separated relative to $S$ and $k<\theta \leq k+N^S_{=}(R^S_{\mathrm{out}}),$
then the smallest maximizing breakpoint is $t^\star=R^S_{\mathrm{out}}$.
Consequently, the returned cluster recovers $K$ exactly:
\[
\widehat C = \{v\in V:d_c(S,v)<t^\star\} = K. \]
Hence, $F_1(\widehat C,K)=1$.
\end{theorem}

\begin{proof}
The proof is given in Appendix~\ref{proof:multi-seed-metric-sep}.
\end{proof}

When $\hat k=k$, Algorithm~\ref{alg:dynamic} sets $\theta=k+0.5$, so the mass condition holds automatically.

The theorem also covers the case $S=K$ whenever $R^S_{\mathrm{out}}<+\infty$. In this case, $R^S_{\mathrm{in}}=0$, and the condition $k<\theta$ prevents the algorithm from returning the empty set.

\section{Experiments} \label{sec:experiments} 

We evaluate the proposed $\ell_1$ metric-ball framework on $10$ node-attributed graph datasets and compare $F_1$ score and runtime against label-free (unweighted graphs) and label-weighted (classifier-derived edge weights), and classifier-only baselines. Our goal is to determine whether the metric-ball formulation retains the accuracy benefits of side-information-aware diffusion while reducing the computational cost of clustering. 

\subsection{Datasets}
We use $10$ node-attributed publicly-available graph datasets: Cora, CiteSeer, Amazon\,Photo, Amazon\,Computers, Co\-author\,CS, Pubmed, Deezer\,Europe, Coauthor\,Physics, GitHub\,Social, and OGBN-arxiv. Appendix~\ref{app:datasets} reports statistics for both the full graphs and their largest connected components (LCCs).

\subsection{Setup}
We follow the diffusion-based sampling protocol of~\textcite{back2024local}, retaining only the LCC of each graph. For each target class~$c$, the target cluster $K_c$ is the set of retained nodes with label $c$. A trial begins by sampling one seed node from the largest connected component of the class-induced subgraph $G[K_c]$. We run up to 100 trials per class, subject to the size of this class-specific seed pool. For OGBN-arxiv, which is directed in its original form, we symmetrize the adjacency before running diffusion.

In each trial, we first run label-free $\ell_2$ flow diffusion (\fd{}) from the sampled seed node on the unweighted graph. Let $\mathbf{x}^{\mathrm{FD}}$ denote the resulting diffusion potential. We then select the 100 nodes with the largest values of $\mathbf{x}^{\mathrm{FD}}$ and the 100 nodes with the smallest values of $\mathbf{x}^{\mathrm{FD}}$. These 200 nodes form the local training set for a binary logistic regression classifier.

We use the ground-truth target-class membership of these 200 diffusion-selected nodes as labels, corresponding to a fixed annotation budget of 200 node labels per trial. It also removes pseudo-label noise during the classifier training step and provides all weighted methods with the same classifier-derived side information.

A trial is considered active if the resulting 200-node training set contains both positive and negative examples, because both classes are required to fit the binary classifier; trials with only one training label are skipped. The classifier is trained on node features only. We denote its positive-class probability at node $u$ by $\pi_u$, and obtain hard labels as $\widehat y_u=\mathbbm{1}\{\pi_u\ge 1/2\}$.

All local clustering methods except single-seed \fd{} are run in a multi-seed setting using the 100 nodes with the largest \fd{} potentials. Since each trial is determined by a different sampled seed node, the \fd{} potential, the 200-node training set, the classifier, and the multi-seed set are recomputed in every trial.

All experiments were run on the Berzelius cluster using CPU nodes only. Each run used one Julia process with four allocated CPU cores and 128 GB of RAM. All methods were run under the same hardware settings.\footnote{Our code is available at {\color{blue}\url{https://github.com/malika996/l1-metric-ball}}}

\begin{table*}[t]
\centering
\caption{Average $F_1$ and runtime (= \emph{build} + \emph{solve} time) speedup by dataset. Improvement and speedup compare \mbs{} (our main method) with the $F_1$-best baseline ($^\dagger$) among \lfd{}, \lfdP{}, and \slq{}. \fd{} and \clf{} are shown for reference. Higher is better. The average speedup is the mean of the per-dataset ratios.}
\label{tab:main_f1}
\resizebox{.8\textwidth}{!}{
\begin{tabular}{lcclllccr}
\toprule
Dataset & \multicolumn{1}{c}{\fd{}} & \multicolumn{1}{c}{\clf{}} & \multicolumn{1}{c}{\lfd{}} & \multicolumn{1}{c}{\lfdP{}} & \multicolumn{1}{c}{\slq{}} & \multicolumn{1}{c}{\mbs{}} & \multicolumn{1}{c}{$F_1$ Improv.} & \multicolumn{1}{c}{Speedup} \\
\midrule
CiteSeer & 44.8 & 51.1 & 47.7 & 49.7 & \underline{50.2}$^\dagger$ & \textbf{57.9} & $+7.7$ & $23.8\,\times$ \\
Cora & 33.5 & 55.4 & 58.7 & \underline{62.6}$^\dagger$ & 58.7 & \textbf{70.0} & $+7.4$ & $4.0\,\times$ \\
Pubmed & 52.9 & 63.0 & 57.5 & \underline{59.4}$^\dagger$ & 56.3 & \textbf{63.5} & $+4.1$ & $14.0\,\times$ \\
Co\-author\,CS & 43.9 & 67.1 & \underline{71.4}$^\dagger$ & \underline{71.4}$^\dagger$ & 61.4 & \textbf{80.2} & $+8.8$ & $2.9\,\times$ \\
Deezer\,Europe & 50.5 & 56.2 & 47.3 & \underline{48.5}$^\dagger$ & 46.5 & \textbf{55.6} & $+7.1$ & $16.6\,\times$ \\
Amazon\,Photo & 54.5 & 64.7 & \underline{73.0}$^\dagger$ & 71.7 & 68.3 & \textbf{81.0} & $+8.0$ & $2.8\,\times$ \\
Amazon\,Computers & 56.2 & 50.1 & 64.8 & \underline{68.2}$^\dagger$ & 65.7 & \textbf{71.7} & $+3.5$ & $2.4\,\times$ \\
Coauthor\,Physics & 62.7 & 74.0 & 74.0 & \underline{78.6}$^\dagger$ & 65.5 & \textbf{82.3} & $+3.7$ & $8.1\,\times$ \\
GitHub\,Social & 58.6 & 73.1 & \underline{69.6}$^\dagger$ & 67.3 & 61.7 & \textbf{74.3} & $+4.7$ & $12.6\,\times$ \\
OGBN-arxiv & 22.8 & 17.9 & 19.5 & \underline{22.2}$^\dagger$ & 21.5 & \textbf{30.8} & $+8.6$ & $2.2\,\times$ \\
\midrule
Average & 48.0 & 57.3 & 58.4 & \underline{60.0} & 55.6 & \textbf{66.7} & $+6.4$ & $8.9\,\times$ \\
\bottomrule
\end{tabular}
}
\end{table*}

\subsection{Methods and baselines}
\label{subsec:compared_methods}

\separa{Edge weights and costs.} \label{def:edge-weights}
Given classifier probabilities $\pi_u$ and hard labels $\widehat{y}_u$, we define two classifier-derived edge weights. The hard-label weight is
\[
\widehat{w}^{\mathrm{Hard}}_{uv} = \begin{cases}
1, & \widehat{y}_u=\widehat{y}_v,\\
\varepsilon, & \widehat{y}_u\neq\widehat{y}_v,
\end{cases}
\]
and the probability weight is
\[ \widehat{w}^{\mathrm{Prob}}_{uv} = \varepsilon+(1-\varepsilon)\pi_u\pi_v, \]
as in Eq.~\eqref{eq:prob-prior}. The weighted $\ell_2$ methods use these quantities directly as edge weights. For the weighted $\ell_1$ method, the probability weight is converted into the edge cost
\[ c^{\mathrm{Prob}}_{uv} = \left(\widehat{w}^{\mathrm{Prob}}_{uv}\right)^{-\beta}. \]

To additionally incorporate local graph structure, we define
\[ g_{uv}=\min\{x^{\mathrm{FD}}_u,x^{\mathrm{FD}}_v\}, \]
where, recall that $\mathbf{x}^{\mathrm{FD}}$ is the normalized label-free FD potential. 
The corresponding geometrically adjusted edge cost is
\begin{equation}
\label{equation:c-geom}
c^{\mathrm{Geom}}_{uv} = c^{\mathrm{Prob}}_{uv}(\mu+g_{uv})^{-\alpha}. 
\end{equation}

We experiment with the following methods.

\separa{Label-free and classifier baselines.}
\fd{} denotes standard label-free $\ell_2$ flow-diffusion applied to the unweighted graph from a single seed. \clf{} is the raw logistic-regression classifier, thresholded at probability $0.5$, without any additional graph diffusion.

\separa{$\ell_2$ weighted baselines.}
Following~\textcite{back2024local}, $\ell_2$-Hard uses the hard-label edge weights $\widehat{w}^{\mathrm{Hard}}$; we additionally consider $\ell_2$-Prob, a probability-weighted variant using $\widehat{w}^{\mathrm{Prob}}$. Both methods apply weighted $\ell_2$ flow diffusion followed by minimum-conductance sweep rounding.

\separa{Strongly local $q$-norm baseline.}
We include the strongly local $q$-norm-cut method (\slq{}) of \textcite{liu2020strongly}. We apply \slq{} to the unweighted graph because this configuration consistently outperformed its probability-weighted variant; 
Appendix~\ref{app:slq-weighting} reports the comparison. \slq{} uses the same multi-seed set as the other multi-seed methods, and its output is rounded using the same sweep procedure as the $\ell_2$ flow-diffusion baselines.

\separa{$\ell_1$ metric-ball methods.}
Our main method, \mbs{}, uses the geometrically adjusted edge costs $c^{\mathrm{Geom}}$ as in Eq.~\eqref{equation:c-geom}. It then applies the dynamically-stopped multi-source Dijkstra procedure in Algorithm~\ref{alg:dynamic} to identify the optimal metric-ball boundary. Thus, \mbs{} combines classifier confidence with the local structure identified by the initial label-free diffusion. Appendix~\ref{app:structural-term} also evaluates the probability-only variant \mb{}, which uses $c^{\mathrm{Prob}}$ without the structural adjustment.

\subsection{Hyper\-parameters and evaluation setting}
\label{subsec:hyperparams-eval}

For the edge weights and costs defined in Section~\ref{subsec:compared_methods}, we set $\varepsilon=0.01$ for all classifier-derived edge weights. For \mbs{}, we fix $\mu=0.01$ and $\alpha=4$ in the geometric adjustment and tune $\beta\in\{0.5,2,4\}$ in the probability-based edge cost. The probability-only variant \mb{} uses the same grid for $\beta$. Appendix~\ref{app:hp-sensitivity} provides a wider sensitivity analysis of the hyper\-parameters $\varepsilon$, $\beta$, $\mu$, and $\alpha$.

Following \textcite{back2024local}, we set the target scale from the ground truth: $\hat k = |K|$ for \mb{} and \mbs{}, and
$\mathrm{vol}(K)$ for the $\ell_2$ methods. For the weighted $\ell_2$ baselines we tune the source-mass multiplier $\theta_{\mathrm{mult}}\in\{2,3,5\}$. For \slq{}, $q$ is the norm parameter, $\gamma$ controls localization around the seed set, and $\kappa$ promotes a sparse local solution. We tune $q\in\{1.2,1.4,1.6,2.0,4.0,8.0\}$, $\gamma\in\{0.05,0.1\}$, and $\kappa\in\{0.002,0.005,0.01\}$, while fixing the additional loss-shape parameters $\rho=0.5$ and $\delta=0$.

For each method and trial, we select the hyper\-parameter setting that yields the best $F_1$ score for that method using ground-truth labels, following the protocol of~\textcite{back2024local}. Since the same selection rule is applied to all methods, the reported $F_1$ scores compare the best attainable performance of each method under the same evaluation protocol. The dataset-level $F_1$ is then computed by first averaging these per-trial best scores over active trials within each class, and then averaging over classes.\footnote{Classes with 100 or fewer nodes are excluded for all methods; this affects only 1 out of 40 classes on OGBN-arxiv and no classes on the other datasets.}

For each trial, runtime is taken from the same configuration that achieves the highest $F_1$ score. We apply the same two-stage aggregation used for $F_1$: first over active trials within each class and then across classes.

\subsection{Results}
\separa{Accuracy and runtime.}
Table~\ref{tab:main_f1} summarizes the principal accuracy--runtime comparison. \mbs{} achieves higher $F_1$ than the strongest competing local graph-clustering baseline on all $10$ datasets, with an average improvement of 6.4 in $F_1$ measure. The largest gains are observed on Co\-author\,CS and OGBN-arxiv, where \mbs{} improves the $F_1$ measure by 8.8 and 8.6 points, respectively.

\mbs{} is also faster than the best performing baselines on all $10$ datasets, with method-specific build-plus-solve speedups ranging from $2.2\,\times$ to $23.8\,\times$ and an average speedup of $8.9\,\times$. Here, build time is the construction of method-specific edge weights or lengths, and solve time is the subsequent cluster computation. The advantage is larger in the solve phase: \mbs{} is at least $34.0$ times faster on every dataset, with an average speedup of $123.2\,\times$. Appendix~\ref{app:runtime-analysis} provides the complete runtime statistics, solve-only results, and build--solve decomposition. Overall, under the same shared sampling and classifier pipeline, the metric-ball formulation improves clustering quality while substantially reducing the cost of producing a cluster.

\section{Discussion}
\label{sec:discussion}

Drawing on our theoretical analysis and experimental study, we highlight the following points.

\separa{Accuracy--runtime trade-off.}
Side information improves accuracy by shaping edge lengths toward the target region. Our joint flow--strength objective makes this connection explicit by optimizing edge strengths together with the flow and eliminating them in closed form (Section~\ref{sec:formulation}). In the uniform-capacity setting, our approach gives weighted $\ell_1$ diffusion with an exact metric-ball solution, so \mbs{} uses a dynamically stopped Dijkstra search rather than an iterative numerical solver. Including preprocessing, \mbs{} remains faster end-to-end on all 10 datasets, with an average speedup of $1.25\times$ (Appendix~\ref{app:runtime-analysis}).

\separa{Structural signal and parameter robustness.}
The structural factor complements the classifier prior by anchoring the metric to the region supported by the initial label-free diffusion. It improves the~$F_1$ score on $8$ of $10$ datasets and recovers most of the gap to $\ell_2$ diffusion under an uninformative prior (Appendix~\ref{app:structural-term}).
The sensitivity study identifies a useful parameter region across datasets, with~$\beta$ having the strongest effect (Appendix~\ref{app:hp-sensitivity}). With one fixed hyperparameter setting per method across all datasets and trials, \mbs{} remains best on all 10 datasets (Appendix~\ref{app:fixed-setting}). More generally, the joint-objective family in Appendix~\ref{app:general-objective} still reduces in closed form to a weighted $p$-norm flow-diffusion problem; the exact shortest-path metric-ball structure is the $p=1$ case. 

\separa{Limitations.}
The main limitation is the need for an estimate of the target cluster size, which determines the metric-ball boundary. Unlike the $\ell_2$ flow-diffusion baselines, \mbs{} uses this estimate directly and does not require tuning an additional source-mass multiplier. Across all 10 datasets, \mbs{} remains ahead of $\ell_2$-Hard under the tested $\pm25\%$ target-scale perturbations; underestimation is generally more harmful than overestimation (Appendix~\ref{app:size-robustness}).

\section{Conclusion}
\label{sec:conclusion}

We introduced a prior-regularized joint flow--strength formulation for local graph clustering. Eliminating the edge strengths yields weighted $\ell_1$ diffusion, whose shortest-path geometry gives an exact metric-ball algorithm based on dynamically-stopped Dijkstra search, without an iterative solver. Across $10$ datasets, \mbs{} improves $F_1$ by 6.4 points and achieves an average $8.9\,\times$ build-plus-solve speedup over the $F_1$-best local
graph-clustering baselines. These results show that side information can improve accuracy while the resulting metric geometry enables efficient clustering.

\begin{acks}

This work was supported by the Swedish Research Council through the project ExCLUS (grant no.~2024-05603) and the Centre for AI Reasoning in Mathematics and Software (grant no.~2026-02116); by the Marie Curie Doctoral Network ARMADA, funded by the European Union under grant agreement no.~101168951; and by the Wallenberg AI, Autonomous Systems and Software Program (WASP), funded by the Knut and Alice Wallenberg Foundation. Computational resources were provided on the Berzelius system funded by the Knut and Alice Wallenberg Foundation and operated by NAISS.
\end{acks}

\printbibliography

\appendix

\section{Proofs}
\label{app:proofs}

The first part of the appendix collects the proofs omitted from the main text, grouped by the result they support. The weighted $\ell_1$ reduction is presented in
Appendix~\ref{app:proof-l1-reduction}, the dual geometry and metric-ball characterization are presented in Appendix~\ref{app:proof-dual-geometry}, the correctness of algorithms is proved in 
Appendix~\ref{app:proof-algorithms}, and the metric-separation recovery guarantee is presented in Appendix~\ref{app:proof-recovery}.

\subsection{Proofs for the weighted $\ell_1$ reduction}
\label{app:proof-l1-reduction}

\subsubsection{Proof of Theorem~\ref{thm:reduction}}
\label{proof:l1-reduction}
\begin{proof}
Fix a feasible flow $\mathbf{f}$. Since the constraint does not involve
$\mathbf{w}$, the minimization over $\mathbf{w}$ decomposes edge by edge:
\[
    \min_{w_e\geq 0}
    \left\{
        \frac{1}{2}\psi(f_e,w_e)
        +
        \rho\frac{w_e}{\widehat w_e}
    \right\}.
\]

If $f_e\neq 0$, finite cost requires $w_e>0$. Setting the derivative
with respect to $w_e$ equal to zero gives
\[
    -\frac{1}{2}\frac{f_e^2}{w_e^2}
    +
    \frac{\rho}{\widehat w_e}
    =
    0,
    \text{ hence }
    w^\star_e
    =
    |f_e|
    \sqrt{\frac{\widehat w_e}{2\rho}}.
\]

Substituting this value into the edge objective gives
$\sqrt{2\rho/\widehat w_e}\,|f_e| = c_e|f_e|$. This edge-wise minimization is the standard variational form of the weighted $\ell_1$ norm.
If $f_e=0$, the minimum is attained at $w^\star_e=0$ with value zero, which is again equal to $c_e|f_e|$. Summing over edges gives  problem~\eqref{eq:l1-flow}, and the edge-wise minimizer for $\mathbf{w}^\star$ is given by Eq.~\eqref{eq:opt-strength}.
\end{proof}

\subsection{Proofs for the dual geometry}
\label{app:proof-dual-geometry}

\subsubsection{Proof of Theorem~\ref{thm:dual}}
\label{proof:dual}
\begin{proof}\!Consider dual variables $\mathbf{x}\geq \mathbf{0}$ and the constraint
$\mathbf{B}^\top\mathbf{f}\leq\mathbf{b}$. The Lagrangian is
\begin{equation*}
    L(\mathbf{f},\mathbf{x}) =  \sum_{e\in E} c_e |f_e|  + \mathbf{x}^\top(\mathbf{B}^\top\mathbf{f}-\mathbf{b}).
\end{equation*}
Since
$\mathbf{x}^\top\mathbf{B}^\top\mathbf{f}=(\mathbf{B}\mathbf{x})^\top\mathbf{f}$,
we can write
\begin{equation*}
    L(\mathbf{f},\mathbf{x}) = \sum_{e\in E} \left(c_e|f_e|+(\mathbf{B}\mathbf{x})_e f_e\right) - \mathbf{b}^\top\mathbf{x} .
\end{equation*}
The minimization over $\mathbf{f}$ can be decomposed over the graph edges. For each edge $e$, it is
\begin{equation*}
     \inf_{f_e\in\mathbb{R}} \left(c_e|f_e|+(\mathbf{B}\mathbf{x})_e f_e\right) =
    \begin{cases}
        0, & |(\mathbf{B}\mathbf{x})_e|\leq c_e,\\
        -\infty, & |(\mathbf{B}\mathbf{x})_e|>c_e,
    \end{cases}
\end{equation*}
since the linear term dominates the absolute value whenever its slope
exceeds $c_e$ in magnitude. Therefore the dual function is finite exactly
when $\mathbf{x}\geq \mathbf{0}$ and $|(\mathbf{B}\mathbf{x})_e|\leq c_e$ for
every edge $e$. In that case,
\begin{equation*}
    -\mathbf{b}^\top\mathbf{x} =
    -(\mathbf{t}-\boldsymbol{\delta})^\top\mathbf{x}  =
    (\boldsymbol{\delta}-\mathbf{t})^\top\mathbf{x} .
\end{equation*}

Thus the dual is given by Problem~\eqref{eq:dual}, and strong duality follows from the strict
feasibility assumption. Finally, for an edge $e=(u,v)$ oriented from $u$ to
$v$, the incidence convention of Section~\ref{sec:setup} gives
$(\mathbf{B}\mathbf{x})_e = x_v - x_u$, so
$|(\mathbf{B}\mathbf{x})_e| = |x_u - x_v|$ independently of the orientation,
which is Eq.~\eqref{eq:lipschitz-edge}.
\end{proof}

\subsubsection{Proof of Lemma~\ref{lem:distance-lb}}
\label{proof:distance-lb}
\begin{proof}
Fix any path $P=(s=v_0,v_1,\dots,v_\ell=v)$. The Lipschitz constraints imply
\[
x_{v_{j+1}} \ge x_{v_j} - c_{v_j v_{j+1}} \text{ for each } j,
\]
hence telescoping yields
\[
x_v \ge x_s - \sum_{j=0}^{\ell-1} c_{v_j v_{j+1}}.
\]

Taking the minimum over all paths gives $x_v \ge x_s - d_c(s,v)$. Combining with $x_v\ge 0$ completes the proof of Eq.~\eqref{eq:distance-lb}.
\end{proof}

\subsubsection{Proof of Lemma~\ref{lem:cone-feasible}}
\label{proof:cone-feasible}
\begin{proof}
Clearly $x^{(t)}\ge 0$ and $x^{(t)}_s = \max\{0,t-d_c(s,s)\}=t$. Let $\{u,v\}\in E$ be an edge. By triangle inequality for shortest paths,
\[
d_c(s,u) \le d_c(s,v) + c_{uv}
\text{ and }
d_c(s,v) \le d_c(s,u) + c_{uv},
\]
so $\abs{d_c(s,u)-d_c(s,v)}\le c_{uv}$. Consider the function $\varphi(z)=\max\{0,t-z\}$.
It is 1-Lipschitz on $\RR$ (a contraction), hence
\[
\abs{x^{(t)}_u - x^{(t)}_v}
=
\abs{\varphi(d_c(s,u)) - \varphi(d_c(s,v))}
\le
\abs{d_c(s,u)-d_c(s,v)}
\le c_{uv}.
\]
Thus $\abs{x^{(t)}_u-x^{(t)}_v}\le c_{uv}$ for every edge.
\end{proof}

\begin{remark}
Lemma~\ref{lem:cone-min} follows immediately by applying Lemma~\ref{lem:distance-lb} with $x_s = t$.
\end{remark}

\subsubsection{Proof of Theorem~\ref{thm:single-seed-metric-ball}}
\label{proof:single-seed-metric-ball}
\begin{proof}
Let $F(x):=(\theta-1)x_s-\sum\limits_{v\neq s}x_v$ denote the objective function of the dual Problem~\eqref{eq:single-seed-dual-objective}.

($\Leftarrow$) 
For any $t \ge 0$, by Lemma~\ref{lem:cone-feasible}, $x^{(t)}$ is feasible in Problem~\eqref{eq:single-seed-dual-objective} and $x^{(t)}_s = t$. Therefore, $ F(x^{(t)})=(\theta-1)t-\sum_{v\neq s}\max\{0,t-d_c(s,v)\}=g(t)$. Hence, the optimal value of Problem~\eqref{eq:single-seed-dual-objective} is at least $\max_{t\ge 0} g(t)$. 

($\Rightarrow$) Conversely, let $x$ be any feasible point of the dual Problem~\eqref{eq:single-seed-dual-objective} and set $t = x_s \ge 0$. By Lemma~\ref{lem:cone-min}, for all $v$, we have  $x_v \ge x^{(t)}_v$, so $F(x) = (\theta-1)t-\sum_{v\neq s} x_v \le (\theta-1)t-\sum_{v\neq s} x_v^{(t)} = g(t) \le \max_{t\ge 0} g(t)$. Thus, the optimal value of Problem~\eqref{eq:single-seed-dual-objective} is at most $\max_{t\ge 0} g(t)$. 

\smallskip
Combining the two inequalities, we get that the optimal value of Problem~\eqref{eq:single-seed-dual-objective} is equal to $\max_{t\ge 0} g(t)$. 

If $t\in \arg\max_{t\ge 0} g(t)$, then $x^{(t)}$ is feasible and $F(x^{(t)}) = g(t)$,  so $x^{(t)}$ is optimal for the dual. Finally, the returned cluster is 
\[
\widehat C = \{v : x^{(t^\star)}_v > 0\}
= \{v : d_c(s,v) < t^\star\}
= B(t^\star), 
\]
where $t^\star$ is the smallest maximizing break\-point. 
\end{proof}

\subsubsection{Proof of Theorem~\ref{thm:multi-seed-metric-ball}}
\label{proof:multi-seed-metric-ball}
\begin{proof}
Fix a common seed potential $t$. The lower-bound argument in Section~\ref{subsec:multi-seed} shows that every feasible tied-seed potential satisfies
\[
x_v\geq \max\{0,t-d_c(S,v)\} \qquad \forall v\in V.
\]
The vector $x^{(t)}$ defined in~\eqref{eq:multi-seed-cone} is feasible: the function $z\mapsto\max\{0,t-z\}$ is $1$-Lipschitz, and
$d_c(S,\cdot)$ changes across any edge by at most that edge length. Therefore, $x^{(t)}$ is the pointwise-minimal feasible potential at height $t$.

Since all non-seed potentials have negative coefficients in the dual objective, the best feasible potential for fixed $t$ is this pointwise-minimal one. Substituting $x^{(t)}$ into the tied-seed dual objective gives $g_S(t)$. Therefore, optimizing the tied dual problem reduces to maximizing $g_S(t)$ over
$t\geq0$. Finally, $x_v^{(t^\star)}>0 \quad\Longleftrightarrow\quad d_c(S,v)<t^\star$, 
so the induced support is the strict seed-set metric ball.
\end{proof}

\subsection{Proofs for algorithms' correctness}
\label{app:proof-algorithms}

\subsubsection{Proof of Lemma~\ref{lemma:breakpoint-optim}}
\label{proof:breakpoint-optim}

\begin{proof}
Let $d(v):=d_c(S,v)$. The function $g_S$ in Eq.~\eqref{eq:g-multi} is concave and piecewise linear with break\-points $T = \{d(v)\}_{v \in V}$, since it is a sum of the linear term $(\theta-|S|)t$ and the concave terms $-h_v(t) := -\max\{0, t-d(v)\}$.

\separa{One-sided derivatives.} Consider a positive breakpoint $t>0$. For each $v\notin S$, the term $-h_v(t)=-\max\{0,t-d(v)\}$ contributes $-1$ to the left derivative $g'_{S,-}(t)$ once $t$ has strictly passed $d(v)$, but already contributes $-1$ to the right derivative $g'_{S,+}(t)$ as soon as $t$ reaches $d(v)$; that is,
\begin{align*}
g'_{S,-}(t) = (\theta - |S|) - |\{v\notin S : d(v)<t\}|,\\
g'_{S, +}(t) = (\theta - |S|) - |\{v\notin S : d(v)\le t\}|.
\end{align*}
Since $d(s) = 0$ for every $s\in S$ and $t>0$, 

\[
|\{v\notin S: d(v) < t\}| = N_{<}(t) - |S|, \;
|\{v\notin S: d(v) \le t\}| = N_{\le}(t) - |S|,
\]
so that
\[
g'_{S, -}(t) = \theta - N_{<}(t), \; g'_{S,+}(t) = \theta - N_{\le}(t).
\]
At a positive breakpoint, for each $v\notin S$ satisfying $d(v)=t$, Lemma~\ref{lemma:subgrad} (see below) gives $\partial h_v(t)=[0,1]$. Hence, the concave term $-h_v$ has superdifferential $\partial^{+}(-h_v)(t)=[-1,0]$. Therefore,
\[
\partial^{+}g_S(t) = [g'_{S, +}(t), g'_{S,-}(t)] = [\theta - N_{\le}(t),\ \theta - N_{<}(t)].
\]

\separa{Optimality.}
For a positive breakpoint $t>0$, concavity implies that $t$ maximizes $g_S$ if and only if $0\in\partial^{+}g_S(t)$, which is equivalent to
\begin{equation}
\label{equation:range}
N_{<}(t)\le \theta\le N_{\le}(t).
\end{equation}

At $t=0$, positive edge lengths imply $N_{<}(0)=0$ and $N_{\leq}(0)=|S|$. Moreover, $g'_{S,+}(0)=\theta-|S|$. Since the optimization is over $t\geq0$ and $g_S$ is concave, the boundary point $0$ is a maximizer if and only if $g'_{S,+}(0)\leq0$, or equivalently, $\theta\leq|S|$. Since $\theta>0$, this is precisely Inequalities~\eqref{equation:range} evaluated at $t=0$.

\separa{Smallest maximizing break\-point.} 
Consider a positive maximizing breakpoint. If $N_{<}(t)=\theta$, then $g'_{S,-}(t) = \theta - N_<(t) = 0$, so $g_S$ is flat immediately to the left of $t$. Hence, a smaller break\-point attains the same value of $g_S$, and $t$ is not the smallest maximizer. Therefore, a positive smallest maximizing breakpoint must satisfy Inequalities~\eqref{equation:range} with the left inequality strict.

Conversely, suppose that a positive breakpoint $t$ satisfies Inequalities~\eqref{equation:range} with the left inequality strict. Then $0\in\partial^{+}g_S(t)$, so $t$ is a maximizer, and moreover $g'_{S, -}(t)=\theta-N_{<}(t)>0$. If there were a smaller break\-point $t'<t$ that were also a maximizer, then by concavity $g_S$ would be constant on $[t',t]$, which would imply $g'_{S,-}(t)=0$, a contradiction. Hence, $t$ is the smallest maximizing breakpoint.

Finally, if $t=0$ is a maximizer, then it is automatically the smallest maximizing breakpoint. Because $\theta>0$, its optimality condition $0<\theta\leq|S|$ is exactly Inequalities~\eqref{equation:range} with the left inequality strict.
\end{proof}

\begin{lemma} 
\label{lemma:subgrad}
Let $a\in\mathbb{R}$ be fixed and define $f(t) =\max\{0,t-a\}, \; t\in\mathbb{R}$. 
Then, $f$ is convex and its subdifferential is 
\[
\partial f(t)=
\begin{cases}
\{0\}, & t<a\\
[0,1], & t=a\\
\{1\}, & t>a
\end{cases}
\]
\end{lemma}

\begin{proof}
As the pointwise maximum of two affine functions, $f$ is convex. For $t\neq a$, $f$ is affine near $t$, with $f'(t)=0$ for $t<a$ and $f'(t)=1$ for $t>a$, so $\partial f(t)=\{f'(t)\}$. At $t=a$, the one-sided derivatives are $f'_-(a)=0$ and $f'_+(a)=1$; since $f$ is convex, $\partial f(a)=[f'_-(a),f'_+(a)]=[0,1]$.
\end{proof}

\subsubsection{Proof of Proposition~\ref{prop:dijkstra-order}}
\label{proof:dijkstra-order}

\begin{proof}
Let $\delta_k$ be the distance of the $k$-th settled vertex $v_k$. Since $v_k$ is extracted as the smallest valid entry in the priority queue, every other valid entry at that time has value at least $\delta_k$.

After settling $v_k$, an unsettled vertex $u$ either keeps its current value, which is at least $\delta_k$, or receives a new tentative value through the relaxation of $(v_k, u)$:
$\delta_k + c(v_k, u) \ge \delta_k$, 
because edge weights are nonnegative. Thus, every valid queue entry after processing $v_k$ has value at least $\delta_k$, so $\delta_{k+1} \ge \delta_k$.

By the correctness of Dijkstra's algorithm, each settled distance equals the true shortest-path distance,
\[d_c(S, v_1) \le d_c(S, v_2) \le \cdots.
\]
\end{proof}

\subsubsection{Proof of Theorem~\ref{thm:dynamic-correctness}}
\label{proof:dynamic-correctness}

\begin{proof}
By Proposition~\ref{prop:dijkstra-order}, vertices are settled in non-decreasing distance order. Before processing the complete group of vertices at distance $t$, exactly $N_{<}(t)$ vertices have been settled. After processing this group, exactly $N_{\leq}(t)$ vertices have been settled.

Therefore, the algorithm stops at the first distance $t$ satisfying
\[
N_{<}(t)<\theta\leq N_{\leq}(t).
\]

By Lemma~\ref{lemma:breakpoint-optim}, this distance is $t^\star$. The algorithm returns all vertices settled before the boundary group, which are 
\[
\{v\in V: d_c(S,v)<t^\star\}.
\]
When $\theta\leq |S|$, the smallest maximizing break\-point is $t^\star=0$, and the returned strict seed-set metric ball is empty.
\end{proof}

\subsection{Proofs for metric-separation recovery}
\label{app:proof-recovery}

\subsubsection{Proof of Theorem~\ref{thm:multi-seed-metric-sep}} 
\label{proof:multi-seed-metric-sep}

\begin{proof}
By strict separation relative to $S$, every vertex in $K$ has distance smaller than $R^S_{\mathrm{out}}$, while every vertex outside $K$ has distance at least $R^S_{\mathrm{out}}$. Therefore,
\[ \{v\in V:d_c(S,v)<R^S_{\mathrm{out}}\}=K. \]

Since $R^S_{\mathrm{out}}<+\infty$, it is attained by at least one vertex outside $K$ and is therefore a breakpoint. Using the notation of Lemma~\ref{lemma:breakpoint-optim}, we have
\[ N_{<}(R^S_{\mathrm{out}})=k \]
and
\[ N_{\leq}(R^S_{\mathrm{out}}) = k+N^S_{=}(R^S_{\mathrm{out}}).
\]
The assumed mass condition therefore gives
\[ N_{<}(R^S_{\mathrm{out}}) < \theta
\leq N_{\leq}(R^S_{\mathrm{out}}).
\]

Applying Lemma~\ref{lemma:breakpoint-optim}, we conclude that $R^S_{\mathrm{out}}$ is the smallest maximizing breakpoint. Hence,
\[
t^\star=R^S_{\mathrm{out}},
\]
and the returned cluster is
\[ \widehat C = B_S(t^\star) = \{v\in V:d_c(S,v)<R^S_{\mathrm{out}}\} = K. \]
\end{proof}

\section{Datasets}
\label{app:datasets}

Table~\ref{tab:full_data_stats} reports statistics for each graph dataset, both for the full graph as well as restricted to its largest connected component (LCC). All experiments are run on the LCC-restricted graphs. 

\begin{table*}[t]
  \caption{Dataset statistics, ordered by number of edges. OGBN-arxiv is symmetrized by adding an undirected edge whenever a directed edge exists between two nodes.}
  \label{tab:full_data_stats}
  \begin{tabular}{lrrrrrr}
    \toprule
& \multicolumn{2}{c}{Full graph} & \multicolumn{2}{c}{LCC} &         &    \\
    \cmidrule(lr){2-3}\cmidrule(lr){4-5}
    Dataset           & Nodes    & Edges       & Nodes    & Edges       & Features & Classes \\
    \midrule
    CiteSeer          & 3\,327   & 4\,552      & 2\,120   & 3\,679      & 3\,703  & 6  \\
    Cora              & 2\,708   & 5\,278      & 2\,485   & 5\,069      & 1\,433  & 7  \\
    Pubmed            & 19\,717  & 44\,324     & 19\,717  & 44\,324     & 500     & 3  \\
    Co\-author\,CS       & 18\,333  & 81\,894     & 18\,333  & 81\,894     & 6\,805  & 15 \\
    Deezer\,Europe     & 28\,281  & 92\,752     & 28\,281  & 92\,752     & 31\,241 & 2  \\
    Amazon\,Photo      & 7\,650   & 119\,081    & 7\,487   & 119\,043    & 745     & 8  \\
    Amazon\,Computers  & 13\,752  & 245\,861    & 13\,381  & 245\,778    & 767     & 10 \\
    Coauthor\,Physics  & 34\,493  & 247\,962    & 34\,493  & 247\,962    & 8\,415  & 5  \\
    GitHub\,Social     & 37\,700  & 289\,003    & 37\,700  & 289\,003    & 4\,005  & 2  \\
    OGBN-arxiv        & 169\,343 & 1\,157\,799 & 169\,343 & 1\,157\,799 & 128     & 40 \\
    \bottomrule
  \end{tabular}
\end{table*}

\section{Supplementary experimental results}
\label{app:experiments}

This section complements the main comparison with a structural signal ablation (Appendix~\ref{app:structural-term}), extended runtime analysis (Appendix~\ref{app:runtime-analysis}), a comparison of weighted and unweighted \slq{} (Appendix~\ref{app:slq-weighting}), hyper\-parameter sensitivity (Appendix~\ref{app:hp-sensitivity}), fixed hyperparameter settings (Appendix~\ref{app:fixed-setting}) and robustness to target-size mis\-est\-i\-ma\-tion (Appendix~\ref{app:size-robustness}).

\subsection{Effect of the structural term}
\label{app:structural-term}

\separa{Motivation.} Our joint formulation reduces exactly to a weighted $\ell_1$ flow diffusion problem (Theorem~\ref{thm:reduction}). The $\ell_1$ objective is convex but not strictly convex, so multiple routing patterns may be optimal when routes have equal cost. Small changes in edge costs can therefore cause the selected optimum to change abruptly. In contrast, the quadratic $\ell_2$ objective penalizes concentrated flow and generally varies more smoothly. The structural term is intended to reduce this sensitivity by incorporating structural signal into the edge weights. 

We isolate the contribution of the \fd{}-derived structural term under two priors. First, we replace the classifier-derived probability prior with a uniform, uninformative one, testing whether the structural term alone defines a useful local metric. Second, we restore the classifier-derived prior used in the main experiments and measure the additional contribution of the structural term.

\separa{Uniform prior.}
All edges share one prior score, removing the classifier signal. \mbu{} then has equal edge lengths: $d_c$ is hop distance up to scale (Remark~\ref{rem:rho}), the output is a hop ball, and nothing is tuned. \mbus{} scales those lengths by $(\mu+g_{uv})^{-\alpha}$ ($\mu=0.01$, $\alpha=4$), using only the label-free diffusion. \ltwou{} and \ltwog{} run flow diffusion on the unweighted graph and on the graph with edge weights $g_{uv}$, respectively ($\theta_{\mathrm{mult}}\in\{2,3,5\}$).

\begin{table}[t]
\centering
\caption{Average $F_1$ with a uniform prior, with and without structural term.}
\label{tab:uninformative-prior}
\begin{tabular}{lcccc}
\toprule
Dataset
& \mbu{} & \mbus{} & \ltwou{} & \ltwog{} \\
\midrule
CiteSeer
& 44.4 & 51.4 & 50.2 & 48.9 \\
Cora
& 50.1 & 61.2 & 60.7 & 59.9 \\
Pubmed
& 41.4 & 54.5 & 59.1 & 58.0 \\
Co\-author\,CS
& 35.4 & 56.6 & 59.6 & 60.5 \\
Deezer\,Europe
& 38.8 & 50.3 & 48.8 & 47.8 \\
Amazon\,Photo
& 46.0 & 67.6 & 67.9 & 67.0 \\
Amazon\,Computers
& 38.1 & 62.9 & 63.6 & 64.7 \\
Coauthor\,Physics
& 35.8 & 62.9 & 67.4 & 66.7 \\
GitHub\,Social
& 33.8 & 60.3 & 66.8 & 67.0 \\
OGBN-arxiv
& 13.0 & 24.5 & 21.1 & 21.3 \\
\midrule
Average
& 37.7 & 55.2 & 56.5 & 56.2 \\
\bottomrule
\end{tabular}
\end{table}

Table~\ref{tab:uninformative-prior} shows that \mbu{} trails \ltwou{} on every dataset, consistent with greater sensitivity of $\ell_1$ to an uninformative prior. Adding the structural term closes most of this gap: the average difference from \ltwou{} decreases from 18.8 to 1.3 $F_1$ points. \mbus{}, therefore, closely tracks \ltwou{} overall, despite using no classifier signal at all, showing that the structural term alone is enough to largely stabilize $\ell_1$ under an uninformative prior. In contrast, \ltwog{} offers no consistent improvement over \ltwou{} and is slightly worse on $6$ of the $10$ datasets, suggesting that the structural term is less beneficial for $\ell_2$ in this setting.

\begin{table}[t]
\centering
\caption{Average runtime, in milliseconds, to produce one cluster under a uniform prior. Runtime is reported at the hyper\-parameter setting that attains the best $F_1$ for each method. Lower is better.}
\label{tab:uninformative-prior-runtime}
\begin{tabular}{lrr}
\toprule
Dataset & \mbus{} & \ltwou{} \\
\midrule
CiteSeer          & \textbf{1.1}  & 3.2   \\
Cora              & \textbf{0.5}  & 4.3   \\
Pubmed            & \textbf{4.4}  & 123.3 \\
Co\-author\,CS       & \textbf{4.5}  & 39.5  \\
Deezer\,Europe     & \textbf{12.3} & 341.5 \\
Amazon\,Photo      & \textbf{3.7}  & 33.1  \\
Amazon\,Computers  & \textbf{8.8}  & 58.6  \\
Coauthor\,Physics  & \textbf{12.9} & 320.5 \\
GitHub\,Social     & \textbf{27.2} & 778.1 \\
OGBN-arxiv        & \textbf{58.7} & 350.8 \\
\midrule
Average           & \textbf{13.4} & 205.3 \\
\bottomrule
\end{tabular}
\end{table}

Table~\ref{tab:uninformative-prior-runtime} shows this robustness comes without sacrificing speed. \mbus{} remains faster than \ltwou{} on every dataset, showing that the structural term preserves $\ell_1$'s speed advantage while matching $\ell_2$'s robustness under a completely uninformative prior.

\separa{Classifier-derived prior.}
We next use the classifier-derived probability prior $\widehat w^{\mathrm{Prob}}_{uv}$ from Section~\ref{subsec:compared_methods}, and compare \mb{} with \mbs{}. This isolates the incremental contribution of the structural term when classifier probabilities are already available.

\begin{table}[t]
\centering
\caption{Effect of adding the structural term to the classifier-derived probability prior. Improvement is the $F_1$ difference \mbs{} minus \mb{}. Higher is better.}
\label{tab:prob-geom-ablation}
\begin{tabular}{lccc}
\toprule
Dataset
& \mb{} & \mbs{} & Improv. \\
\midrule
CiteSeer & 57.6 & \textbf{57.9} & $+0.3$ \\
Cora & 67.4 & \textbf{70.0} & $+2.6$ \\
Pubmed & \textbf{63.7} & 63.5 & $-0.2$ \\
Co\-author\,CS & 78.2 & \textbf{80.2} & $+2.0$ \\
Deezer\,Europe & \textbf{56.2} & 55.6 & $-0.6$ \\
Amazon\,Photo & 77.5 & \textbf{81.0} & $+3.5$ \\
Amazon\,Computers & 67.2 & \textbf{71.7} & $+4.5$ \\
Coauthor\,Physics & 80.3 & \textbf{82.3} & $+2.0$ \\
GitHub\,Social & 74.2 & \textbf{74.3} & $+0.1$ \\
OGBN-arxiv & 28.1 & \textbf{30.8} & $+2.7$ \\
\midrule
Average & 65.0 & \textbf{66.7} & $+1.7$ \\
\bottomrule
\end{tabular}
\end{table}

Table~\ref{tab:prob-geom-ablation} shows that the structural term improves $F_1$ on $8$ of $10$ datasets and raises the average from 65.0 to 66.7. The largest gains occur on Amazon\,Computers, Amazon\,Photo, and OGBN-arxiv. The small decreases on Pubmed and Deezer\,Europe show that the benefit is not uniform. Overall, the structural term provides complementary local information beyond the classifier probabilities.

\subsection{Extended runtime analysis}
\label{app:runtime-analysis}

\separa{Runtime at the best-$F_1$ setting.}
Table~\ref{tab:app_rt_meanstd} reports runtime at the hyper\-parameter configuration attaining the best $F_1$ in each trial, averaged the same way as $F_1$ in Table~\ref{tab:main_f1}: first over active trials within a class, then over classes. Reported standard deviations are pooled across all active trial--class pairs within a dataset, and therefore reflect variation both within and across classes.

\begin{table*}[t]
\centering
\caption{Average runtime (mean $\pm$ std, in milliseconds) per dataset for the best-$F_1$ hyper\-parameter combination in each trial. Runtime includes \emph{build} and \emph{solve} time. Lower is better.
Speedup is the runtime of the $F_1$-best baseline ($^\dagger$) among \lfd{}, \lfdP{}, and \slq{}, as identified in Table~\ref{tab:main_f1}, divided by the runtime of \mbs{}. When multiple baselines tie in $F_1$, we use the fastest tied baseline. The average speedup is the mean of the per-dataset speedups. \fd{} and \clf{} are shown for reference. \textbf{Bold} indicates the fastest and \underline{underline} the second-fastest clustering method in each row.}
\label{tab:app_rt_meanstd}
\resizebox{\textwidth}{!}{
\begin{tabular}{lcccccccc}
\toprule
Dataset
& \fd{} & \clf{} & \lfd{} & \lfdP{} & \slq{}
& \mb{} & \mbs{}
& Speedup over \\
&  &  &  &  &  &  & 
& $F_1$-best baseline \\
\midrule
CiteSeer
& 12.4$\,\pm\,$18.1
& 30.1$\,\pm\,$22.8
& \textbf{2.7$\,\pm\,$4.7}
& \underline{2.9$\,\pm\,$5.2}
& 83.2$\,\pm\,$96.9$^\dagger$
& 5.0$\,\pm\,$11.1
& 3.5$\,\pm\,$6.5
& $23.8\,\times$ \\
Cora
& 11.0$\,\pm\,$16.1
& 8.9$\,\pm\,$17.2
& 3.0$\,\pm\,$6.1
& 3.6$\,\pm\,$5.8$^\dagger$
& 62.9$\,\pm\,$84.2
& \textbf{0.5$\,\pm\,$2.5}
& \underline{0.9$\,\pm\,$3.4}
& $4.0\,\times$ \\
Pubmed
& 207.2$\,\pm\,$47.6
& 10.0$\,\pm\,$25.7
& 82.7$\,\pm\,$42.7
& 116.3$\,\pm\,$50.5$^\dagger$
& 228.1$\,\pm\,$90.0
& \textbf{4.8$\,\pm\,$2.0}
& \underline{8.3$\,\pm\,$4.7}
& $14.0\,\times$ \\
Co\-author\,CS
& 124.2$\,\pm\,$111.6
& 106.6$\,\pm\,$15.3
& 29.6$\,\pm\,$31.7$^\dagger$
& 28.2$\,\pm\,$28.4$^\dagger$
& 188.0$\,\pm\,$139.4
& \textbf{4.6$\,\pm\,$5.4}
& \underline{9.8$\,\pm\,$6.9}
& $2.9\,\times$ \\
Deezer\,Europe
& 484.0$\,\pm\,$161.6
& 670.2$\,\pm\,$47.2
& 330.0$\,\pm\,$150.8
& 316.5$\,\pm\,$117.5$^\dagger$
& 392.0$\,\pm\,$141.3
& \textbf{12.5$\,\pm\,$2.7}
& \underline{19.1$\,\pm\,$6.1}
& $16.6\,\times$ \\
Amazon\,Photo
& 89.4$\,\pm\,$58.8
& 11.4$\,\pm\,$15.9
& 29.3$\,\pm\,$28.2$^\dagger$
& 29.9$\,\pm\,$30.9
& 446.1$\,\pm\,$542.3
& \textbf{5.7$\,\pm\,$6.8}
& \underline{10.5$\,\pm\,$10.0}
& $2.8\,\times$ \\
Amazon\,Computers
& 176.1$\,\pm\,$184.5
& 15.6$\,\pm\,$15.7
& 61.3$\,\pm\,$78.5
& 60.8$\,\pm\,$73.6$^\dagger$
& 453.8$\,\pm\,$406.6
& \textbf{14.7$\,\pm\,$14.9}
& \underline{25.6$\,\pm\,$16.7}
& $2.4\,\times$ \\
Coauthor\,Physics
& 685.3$\,\pm\,$407.2
& 227.8$\,\pm\,$30.7
& 222.0$\,\pm\,$240.7
& 233.7$\,\pm\,$221.1$^\dagger$
& 413.4$\,\pm\,$173.7
& \textbf{14.8$\,\pm\,$9.3}
& \underline{29.0$\,\pm\,$12.7}
& $8.1\,\times$ \\
GitHub\,Social
& 874.5$\,\pm\,$92.4
& 122.5$\,\pm\,$34.7
& 481.1$\,\pm\,$235.7$^\dagger$
& 489.8$\,\pm\,$233.6
& 470.2$\,\pm\,$235.1
& \textbf{23.7$\,\pm\,$9.3}
& \underline{38.3$\,\pm\,$11.1}
& $12.6\,\times$ \\
OGBN-arxiv
& 934.4$\,\pm\,$2446.2
& 23.0$\,\pm\,$15.5
& 336.0$\,\pm\,$1114.2
& 335.3$\,\pm\,$937.1$^\dagger$
& 247.8$\,\pm\,$276.7
& \textbf{73.5$\,\pm\,$36.3}
& \underline{155.9$\,\pm\,$45.4}
& $2.2\,\times$ \\
\midrule
Average
& 359.8
& 122.6
& 157.8
& 161.7
& 298.6
& \textbf{16.0}
& \underline{30.1}
& $8.9\,\times$ \\
\bottomrule
\end{tabular}
}
\end{table*}

\separa{Solve time.}
Table~\ref{tab:solve_time} removes method-specific edge-weight construction and compares only the time required to compute the cluster. This isolates the computational effect of replacing an iterative solve with the dynamically stopped metric-ball search.

\begin{table*}[t]
\centering
\caption{Average solve time, in milliseconds, at the best-$F_1$ setting. Speedup is the solve time of the $F_1$-best baseline ($^\dagger$) among \lfd{}, \lfdP{}, and \slq{}, divided by that of \mbs{}. The final row reports arithmetic means across datasets. Lower runtime and higher speedup are better.}
\label{tab:solve_time}
\resizebox{.8\textwidth}{!}{
\begin{tabular}{lrrrrrrrc}
\toprule
Dataset
& \fd{} & \clf{}
& \lfd{} & \lfdP{} & \slq{}
& \mb{} & \mbs{}
& Speedup over \\

&  & 
&  &  & 
&  & 
& $F_1$-best baseline \\
\midrule
CiteSeer
& 12.4 & 30.1
& \underline{2.1}\wdag & 2.3\wdag
& 83.2$^\dagger$
& 3.7
& \textbf{0.1}
& $832.0\,\times$ \\
Cora
& 11.0 & 8.9
& 2.9\wdag & 3.4$^\dagger$ & 62.9\wdag
& \underline{0.2}
& \textbf{0.1}
& $34.0\,\times$ \\
Pubmed
& 207.2 & 10.0
& 81.8\wdag & 115.5$^\dagger$ & 228.1\wdag
& \underline{2.3}
& \textbf{2.3}
& $50.2\,\times$ \\
Co\-author\,CS
& 124.2 & 106.6
& 27.7$^\dagger$ & 26.3$^\dagger$ & 188.0\wdag
& \underline{0.7}
& \textbf{0.6}
& $43.8\,\times$ \\
Deezer\,Europe
& 484.0 & 670.2
& 327.6\wdag & 314.5$^\dagger$ & 392.0\wdag
& \underline{7.8}
& \textbf{7.6}
& $41.4\,\times$ \\
Amazon\,Photo
& 89.4 & 11.4
& 27.8$^\dagger$ & 28.9\wdag & 446.1\wdag
& \underline{0.7}
& \textbf{0.6}
& $46.3\,\times$ \\
Amazon\,Computers
& 176.1 & 15.6
& 58.4\wdag & 58.0$^\dagger$ & 453.8\wdag
& \underline{1.6}
& \textbf{1.4}
& $41.4\,\times$ \\
Coauthor\,Physics
& 685.3 & 227.8
& 217.7\wdag & 229.5$^\dagger$ & 413.4\wdag
& \underline{4.8}
& \textbf{4.5}
& $51.0\,\times$ \\
GitHub\,Social
& 874.5 & 122.5
& 476.9$^\dagger$ & 485.4\wdag & 470.2\wdag
& \underline{13.7}
& \textbf{13.5}
& $35.3\,\times$ \\
OGBN-arxiv
& 934.4 & 23.0
& 311.7\wdag & 307.8$^\dagger$ & 247.8\wdag
& \underline{5.7}
& \textbf{5.4}
& $57.0\,\times$ \\
\midrule
Average
& 359.8 & 122.6
& 153.5 & 157.2
& 298.6
& \underline{4.1}
& \textbf{3.6}
& $123.2\,\times$ \\
\bottomrule
\end{tabular}
}
\end{table*}

\separa{Build--solve decomposition.}
We decompose runtime into edge-cons\-truc\-ti\-on and cluster-computation time to determine which component dominates the cost. We compare \mbs{} with \lfd{}, the hard-label-weighted $\ell_2$ baseline by~\textcite{back2024local}. Unlike Table~\ref{tab:solve_time}, this is a fixed-baseline comparison: \lfd{} is used for every dataset rather than selecting the highest-$F_1$ baseline separately for each one.

\begin{table*}[t]
\centering
\caption{Runtime decomposition of Table~\ref{tab:app_rt_meanstd}, in milliseconds: build, solve, and total time for \mbs{} and \lfd{}. Totals reproduce Table~\ref{tab:app_rt_meanstd}. Solve speedup is $t^{\text{solve}}_{\lfd{}}/t^{\text{solve}}_{\mbs{}}$; the average is the mean of the per-dataset ratios.}
\label{tab:rt_decomp}
\resizebox{.75\textwidth}{!}{
\begin{tabular}{lrrrrrrc}
\toprule
& \multicolumn{3}{c}{\mbs{}}
& \multicolumn{3}{c}{\lfd{}}
& \\
\cmidrule(lr){2-4}\cmidrule(lr){5-7}
Dataset & Build & Solve & Total & Build & Solve & Total & Solve speedup \\
\midrule
CiteSeer           & 3.4   & 0.1  & 3.5   & 0.6  & 2.1   & 2.7   & $21.0\,\times$ \\
Cora               & 0.8   & 0.1  & 0.9   & 0.1  & 2.9   & 3.0   & $29.0\,\times$ \\
Pubmed             & 6.0   & 2.3  & 8.3   & 0.9  & 81.8  & 82.7  & $35.6\,\times$ \\
Co\-author\,CS        & 9.1   & 0.6  & 9.8   & 1.8  & 27.7  & 29.6  & $46.2\,\times$ \\
Deezer\,Europe      & 11.5  & 7.6  & 19.1  & 2.4  & 327.6 & 330.0 & $43.1\,\times$ \\
Amazon\,Photo       & 9.9   & 0.6  & 10.5  & 1.5  & 27.8  & 29.3  & $46.3\,\times$ \\
Amazon\,Computers   & 24.2  & 1.4  & 25.6  & 2.9  & 58.4  & 61.3  & $41.7\,\times$ \\
Coauthor\,Physics   & 24.5  & 4.5  & 29.0  & 4.3  & 217.7 & 222.0 & $48.4\,\times$ \\
GitHub\,Social      & 24.8  & 13.5 & 38.3  & 4.1  & 476.9 & 481.1 & $35.3\,\times$ \\
OGBN-arxiv         & 150.4 & 5.4  & 155.9 & 24.3 & 311.7 & 336.0 & $57.7\,\times$ \\
\midrule
Average            & 26.5  & 3.6  & 30.1  & 4.3  & 153.5 & 157.8 & $40.4\,\times$ \\
\bottomrule
\end{tabular}
}
\end{table*}

\mbs{} is faster than the $F_1$-best baseline on all $10$ datasets in build-plus-solve time, with an arithmetic-mean speedup of $8.9\,\times$. Its solve phase is at least $34.0\,\times$ faster than the $F_1$-best baseline on every dataset. In the fixed comparison with $\ell_2$-Hard, the \mbs{} solve is $40.4\,\times$ faster on average. For \mbs{}, build time exceeds solve time on average, making edge-length construction the dominant remaining method-specific cost.

\separa{End-to-end runtime and locality.}
Table~\ref{tab:end-to-end-runtime} reports the full runtime of each trial, including preprocessing. For \mbs{}, the total covers \fd{}, training-set construction, classifier training, edge-length construction, and the metric-ball search.

\begin{table*}[t]
\centering
\caption{
Per-trial runtime (ms) at the best-$F_1$ setting, as in Table~\ref{tab:main_f1}: shared preprocessing (\fd{}, training-set construction, and classifier training), end-to-end runtime (shared + build + solve) for the best-$F_1$ baseline and \mbs{}, and the percentage of vertices reached and adjacency entries scanned by the \mbs{} search.
}
\label{tab:end-to-end-runtime}
\begin{tabular}{lrrrrrr}
\toprule
Dataset
& Shared (ms)
& Best-$F_1$ baseline (ms)
& \mbs{} (ms)
& Speedup
& Reached (\%V)
& Scanned (\%2E) \\
\midrule
CiteSeer
& 58.9 & 95.6 & 62.4 & $1.53\times$ & 23.0 & 19.9 \\
Cora
& 23.5 & 27.1 & 24.4 & $1.11\times$ & 24.9 & 16.6 \\
Pubmed
& 219.7 & 336.0 & 228.0 & $1.47\times$ & 54.8 & 42.9 \\
Coauthor CS
& 244.3 & 272.5 & 254.1 & $1.07\times$ & 16.4 & 8.1 \\
Deezer Europe
& 1229.6 & 1546.1 & 1248.7 & $1.24\times$ & 76.8 & 65.0 \\
Amazon Photo
& 102.9 & 132.2 & 113.4 & $1.17\times$ & 31.0 & 14.2 \\
Amazon Computers
& 193.9 & 254.7 & 219.5 & $1.16\times$ & 35.6 & 12.5 \\
Coauthor Physics
& 945.7 & 1179.4 & 974.7 & $1.21\times$ & 35.6 & 21.3 \\
GitHub Social
& 1021.7 & 1502.8 & 1060.0 & $1.42\times$ & 85.6 & 58.2 \\
OGBN-arXiv
& 961.3 & 1296.6 & 1117.2 & $1.16\times$ & 15.7 & 5.1 \\
\midrule
Average
& 500.1 & 664.3 & 530.2 & $1.25\times$ & 39.9 & 26.4 \\
\bottomrule
\end{tabular}
\end{table*}

\mbs{} is faster end-to-end on all 10 datasets, with an average speedup of $1.25\times$. The shared preprocessing accounts for 86--98\% of its total runtime. This explains why the end-to-end speedup is smaller than the method-specific build-plus-solve speedup of $8.9\times$.

\subsection{\slq{}: Weighted vs.\ unweighted graph}
\label{app:slq-weighting}

Table~\ref{tab:slq} compares \slq{} on the unweighted graph with the same method on the probability-weighted graph with $\widehat{w}^{\mathrm{Prob}}_{uv}$. Unweighted \slq{} achieves the higher $F_1$ on all $10$ datasets, increasing the average from 51.9 to 55.6. One possible explanation is that probability weighting interacts poorly with \slq{}'s localization parameters $(\gamma,\kappa)$. Runtime results are mixed: unweighted \slq{} is faster on 4 of the 10 datasets, and neither variant has a consistent runtime advantage. Accordingly, we use unweighted \slq{} in Tables~\ref{tab:main_f1} and~\ref{tab:app_rt_meanstd} because of its consistently higher accuracy.

\begin{table*}[t]
\centering
\caption{\slq{} on the unweighted graph vs.\ on the probability-weighted graph. $F_1$: higher is better. Runtime (best-$F_1$ config, build+solve, milliseconds): lower is better.}
\label{tab:slq}
\resizebox{.6\textwidth}{!}{
\begin{tabular}{lcccc}
\toprule
Dataset & $F_1$ (unw.) & $F_1$ (weighted) & RT (unw.) & RT (weighted) \\
\midrule
CiteSeer           & \textbf{50.2} & 48.1 & 83.2 & \textbf{52.9} \\
Cora               & \textbf{58.7} & 55.4 & 62.9 & \textbf{27.1} \\
Pubmed             & \textbf{56.3} & 56.1 & 228.1 & \textbf{224.4} \\
Co\-author\,CS        & \textbf{61.4} & 52.1 & 188.0 & \textbf{120.7} \\
Deezer\,Europe      & \textbf{46.5} & 46.3 & 392.0 & \textbf{390.3} \\
Amazon\,Photo       & \textbf{68.3} & 63.2 & 446.1 & \textbf{409.7} \\
Amazon\,Computers   & \textbf{65.7} & 60.2 & \textbf{453.8} & 609.5 \\
Coauthor\,Physics   & \textbf{65.5} & 58.1 & \textbf{413.4} & 419.4 \\
GitHub\,Social      & \textbf{61.7} & 58.9 & \textbf{470.2} & 494.1 \\
OGBN-arxiv & \textbf{21.5} & 20.9 & \textbf{247.8} & 435.5 \\
\midrule
Average & \textbf{55.6} & 51.9 & 298.6 & 318.4 \\
\bottomrule
\end{tabular}
}
\end{table*}

\subsection{Hyper\-parameter sensitivity} 
\label{app:hp-sensitivity}

\separa{Setup.}
\mbs{} has four hyper\-parameters, grouped into two pairs. The probability-based edge cost $\left(\widehat w^{\mathrm{Prob}}_{uv}\right)^{-\beta}$ depends on the robustness floor $\varepsilon$, which controls the probability weight $\widehat w^{\mathrm{Prob}}_{uv}$, and on the sharpness parameter $\beta$. The structural factor $(\mu+g_{uv})^{-\alpha}$ depends on the offset $\mu$ and exponent $\alpha$. We use a wider grid than in the main experiments:
\[\varepsilon\in\{0.01,0.025,0.05,0.1,0.2\},\quad
\beta\in\{0.5,1,2,4,8,10\},
\]
\[
\mu\in\{0.01,0.05,0.1,0.2,0.5\},\quad
\alpha\in\{0.5,1,2,4,8,10\}.
\]

For each displayed pair of hyper\-parameters, we report the best $F_1$ score over the remaining two hyper\-parameters. Thus, the $(\beta,\varepsilon)$ plots show the performance reachable after tuning $(\mu,\alpha)$, while the $(\mu,\alpha)$ plots show the performance reachable after tuning $(\beta,\varepsilon)$. In the heatmaps, the best cell in each panel is boxed, and cells within $0.5$ $F_1$ points of the best value are outlined.

\begin{figure*}[t]
\centering
\includegraphics[width=\textwidth]{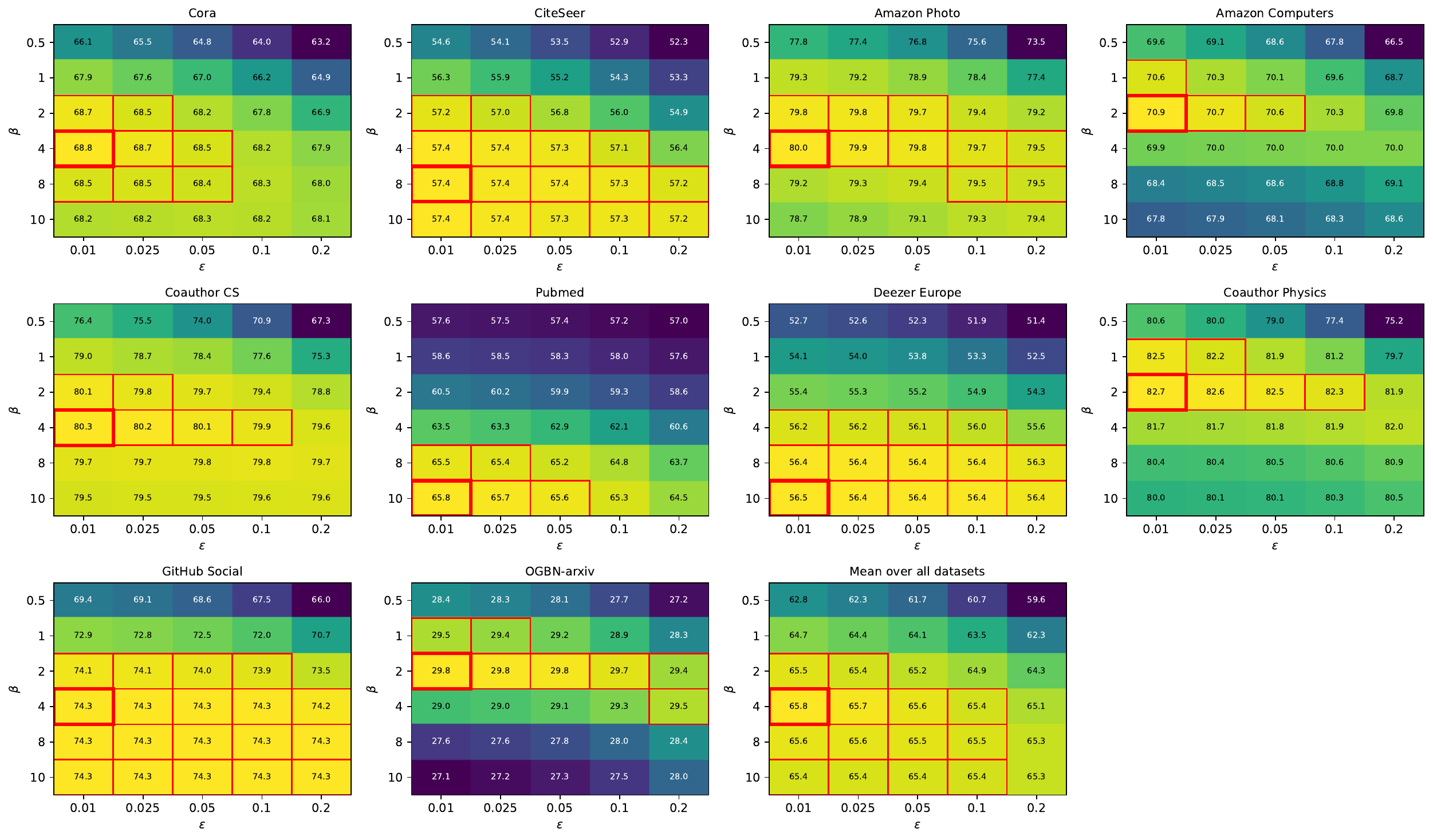}
\caption{$F_1$ over $(\beta,\varepsilon)$, best over $(\mu,\alpha)$, one panel per dataset. The bottom-right panel shows the average over datasets. In each panel, the best cell is boxed and cells within $0.5$ $F_1$ points of the best are outlined. The near-best region is concentrated around $\beta=2$--$4$ and $\varepsilon\in\{0.01,0.025,0.05,0.1\}$; the largest floor, $\varepsilon=0.2$, is less reliable.}
\label{fig:heatmap-beta-eps}
\end{figure*}

\separa{Probability-prior parameters.}
Figure~\ref{fig:heatmap-beta-eps} shows that $\beta$ has the strongest effect. Moderate sharpness, especially $\beta\in\{2,4\}$, performs best on average, while very small or very large values are less reliable across the datasets. The floor $\varepsilon$ has a smaller effect: values between $10^{-2}$ and $10^{-1}$ are generally close to the best result, whereas $\varepsilon=0.2$ is less~reliable.

\begin{figure*}[t]
\centering
\includegraphics[width=\textwidth]{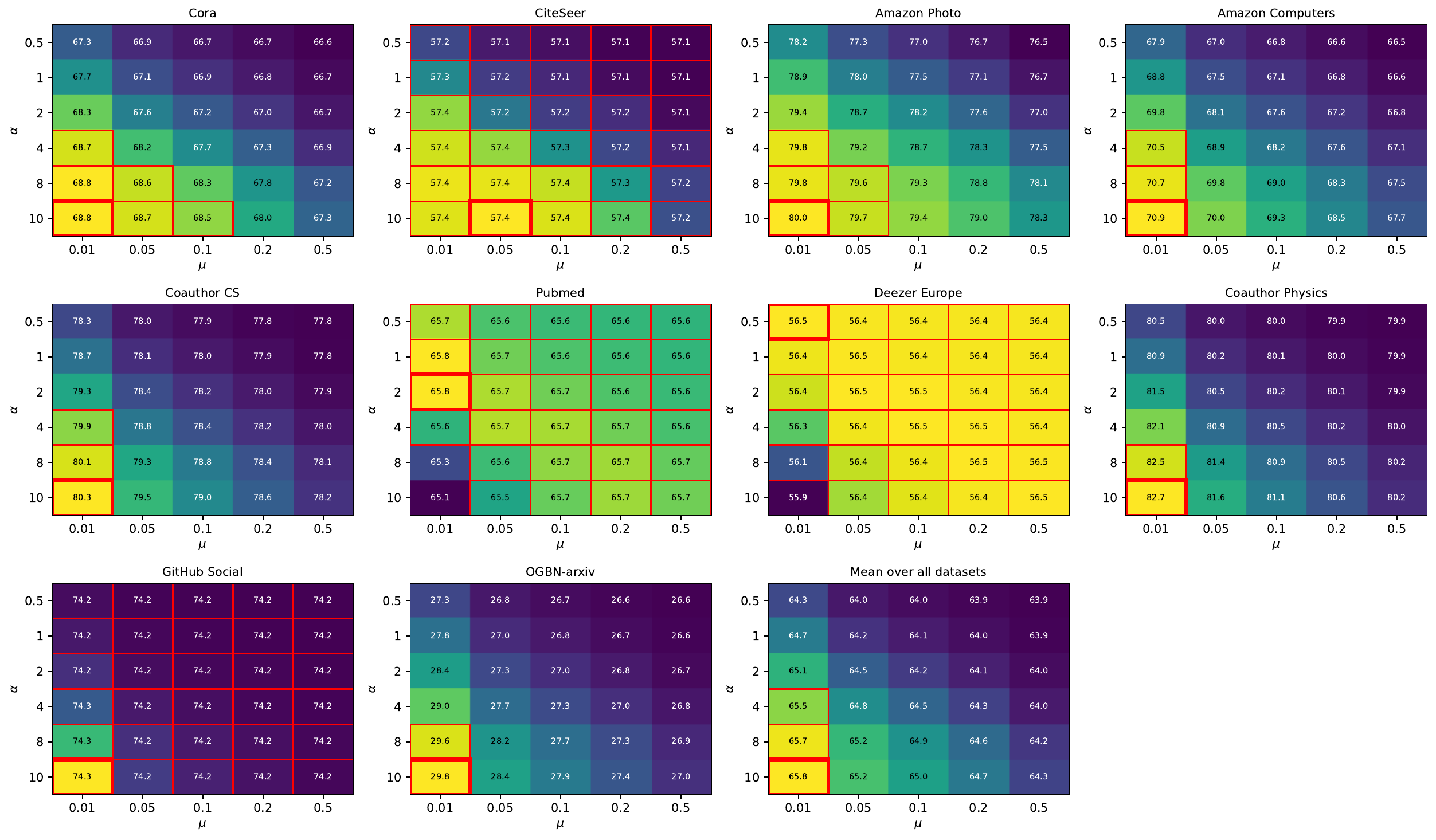}
\caption{$F_1$ over $(\alpha,\mu)$, best over $(\varepsilon,\beta)$, one panel per dataset. The bottom-right panel shows the average over datasets. In each panel, the best cell is boxed and cells within $0.5$ $F_1$ points of the best are outlined. On average, larger $\alpha$ and smaller $\mu$ perform best, although some datasets are relatively insensitive to this pair.}
\label{fig:heatmap-alpha-mu}
\end{figure*}

\separa{Structural parameters.}
Figure~\ref{fig:heatmap-alpha-mu} shows that the average favors larger values of $\alpha$ and smaller values of  $\mu$, though the improvement beyond $\alpha=4$ is modest and several datasets have broad near-best regions. This finding supports the main-experiment choice of $\alpha=4$ while indicating that stronger structural scaling can yield small additional~gains.

\separa{Summary.}
A practical cross-dataset region is
\[
\beta\in\{2,4\},\;
\varepsilon\in[10^{-2},10^{-1}],\;
\alpha\in\{4,8,10\},\;
\mu=0.01.
\]
Among these parameters, $\beta$ has the strongest empirical effect.

\subsection{Fixed hyperparameter settings}
\label{app:fixed-setting}

The main experiments tune hyperparameters separately for each method and trial. We also evaluate each method with one fixed setting across all datasets and trials. For each method, we choose one fixed setting that maximizes average $F_1$: $\ell_2$-Hard uses $\theta_{\mathrm{mult}}=5$; $\ell_2$-Prob uses $\theta_{\mathrm{mult}}=3$; SLQ uses $q=1.6$, $\gamma=0.1$, and $\kappa=0.002$; and
\mbs{} uses $\beta=2$, $\alpha=4$, and $\mu=0.01$ ($\varepsilon=0.01$ throughout). 

\begin{table}[t]
\centering
\caption{%
$F_1$ with one fixed hyperparameter setting per method across all datasets and trials. Gain is the improvement of \mbs{} over the best competing local-clustering baseline on each dataset.}
\label{tab:fixed-setting}
\begin{tabular}{lccccc}
\toprule
Dataset
& $\ell_2$-Hard
& $\ell_2$-Prob
& SLQ
& \mbs{}
& Gain \\
\midrule
CiteSeer          & 47.0 & 47.8 & 43.1 & \textbf{56.8} & +9.0 \\
Cora              & 56.0 & 60.1 & 26.2 & \textbf{68.7} & +8.6 \\
Pubmed            & 56.8 & 57.8 & 54.5 & \textbf{60.5} & +2.7 \\
Coauthor CS       & 66.1 & 68.8 & 36.0 & \textbf{79.9} & +11.1 \\
Deezer Europe     & 47.2 & 48.1 & 44.5 & \textbf{54.4} & +6.3 \\
Amazon Photo      & 67.2 & 69.3 & 52.4 & \textbf{79.8} & +10.5 \\
Amazon Computers  & 60.4 & 64.2 & 51.5 & \textbf{69.9} & +5.7 \\
Coauthor Physics  & 71.6 & 77.0 & 59.9 & \textbf{81.7} & +4.7 \\
GitHub Social     & 69.0 & 61.0 & 56.3 & \textbf{74.0} & +5.0 \\
OGBN-arXiv        & 18.5 & 18.8 & 18.1 & \textbf{29.7} & +10.9 \\
\midrule
Average           & 56.0 & 57.3 & 44.3 & \textbf{65.5} & +7.4 \\
\bottomrule
\end{tabular}
\end{table}

With one fixed setting per method, \mbs{} remains best on all 10 datasets (Tab. \ref{tab:fixed-setting}). Its average gain over the best competing baseline is 7.4 $F_1$ points.

\subsection{Robustness to cluster-size and volume~mis\-est\-i\-ma\-tion}
\label{app:size-robustness}

Both \mb{} and \mbs{}, and our main baseline, \lfd{}, require an estimate of the target cluster's size or volume. We corrupt the true value by a multiplicative factor $\gamma \in \{0.75,\ldots,1.25\}$ in $5\%$ steps: $\hat k = \lfloor \gamma \cdot |K| \rceil$ for our methods' size estimate, and $\hat v = \gamma \cdot \mathrm{vol}(K)$ for \lfd{}'s volume estimate. All other hyper\-parameters are fixed to isolate sensitivity to size/volume mis\-est\-i\-ma\-tion alone: $\varepsilon=0.01$ for all three methods; $\beta=4$ for \mb{} and \mbs{}, with $\mu=0.01$ and $\alpha=4$ additionally fixed for \mbs{}; and $\theta_{\mathrm{mult}}=2$ for \lfd{}.

\begin{figure*}
    \centering
    \includegraphics[width=\textwidth]{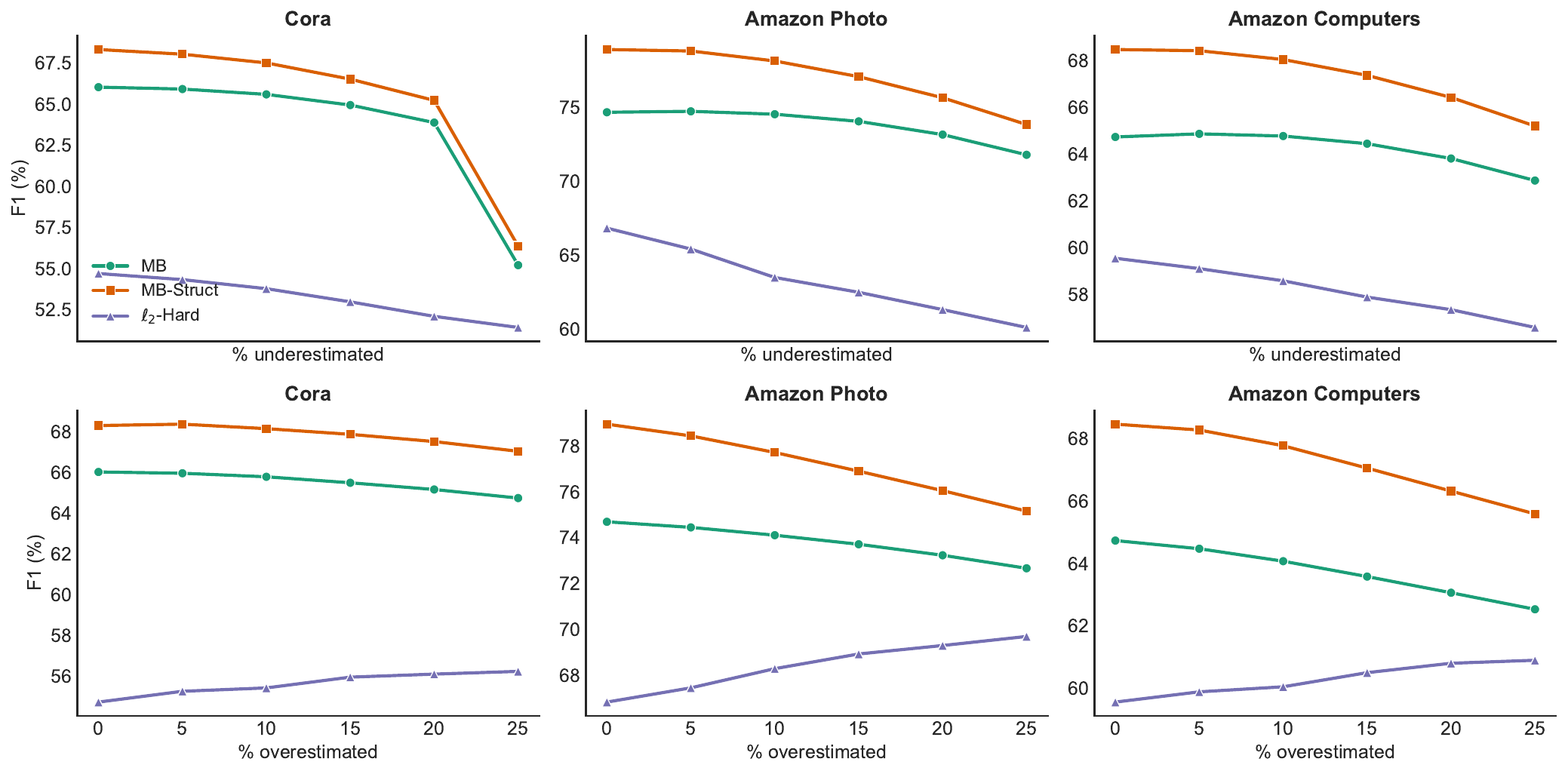}
    \caption{\mbs{} sustains a consistent $F_1$ advantage over \lfd{} across $\pm25\%$ size/volume mis\-est\-i\-ma\-tion. Top: underestimated; bottom: overestimated.}
    \label{fig:gamma-sweep}
\end{figure*}

\begin{table}[t]
\centering
\caption{$F_1$ gain of \mbs{} over \lfd{} (in $F_1$ points) under $25\%$ size/volume underestimation, no error, and $25\%$ overestimation. Positive values indicate \mbs{} remains ahead.}
\label{tab:gamma-gap}
\begin{tabular}{lrrr}
\toprule
Dataset & $-25\%$ & $0\%$ & $+25\%$ \\
\midrule
Cora  & 4.9  & 13.6 & 10.8 \\
Amazon\,Photo      & 13.8 & 12.1 & 5.5 \\
Amazon\,Computers  & 8.6  & 8.9  & 4.7 \\
\bottomrule
\end{tabular}
\end{table}

Underestimation degrades $F_1$ for both methods, but the two respond differently to overestimation (Figure~\ref{fig:gamma-sweep}, Table~\ref{tab:gamma-gap}). For \mbs{}, overestimation also costs accuracy, just less severely than underestimation (Cora: $17.5\%$ relative $F_1$ loss at $-25\%$ versus $1.9\%$ at $+25\%$): a smaller $\hat k$ shrinks the ball and excludes true cluster members, while a larger $\hat k$ only pulls in a few extra boundary nodes. For $\ell_2$-Hard, overestimation does not cost accuracy: its $F_1$ keeps rising as $\hat v$ grows, suggesting that our fixed multiplier $\theta_{\mathrm{mult}}=2$ under-injects mass relative to what $\ell_2$-Hard needs on these three datasets. Even so, \mbs{} remains ahead at every $\gamma$ tested.

\separa{Additional datasets.}
We extend the same analysis to the remaining seven datasets. Table~\ref{tab:gamma-additional} reports $F_1$ for \mbs{} and $\ell_2$-Hard under the same target-scale perturbations.

\begin{table*}[t]
\centering
\caption{
$F_1$ under target-scale perturbations on the remaining seven datasets.
Each entry reports \mbs{}/ $\ell_2$-Hard.
}
\label{tab:gamma-additional}
\begin{tabular}{lccccc}
\toprule
Dataset
& $-25\%$
& $-10\%$
& $0\%$
& $+10\%$
& $+25\%$ \\
\midrule
CiteSeer
& 51.8 / 40.3
& 57.1 / 42.2
& 57.4 / 42.8
& 57.3 / 43.6
& 56.8 / 44.5 \\

Pubmed
& 58.9 / 42.8
& 61.9 / 48.5
& 63.2 / 50.4
& 64.0 / 51.6
& 64.6 / 52.8 \\

Coauthor CS
& 67.1 / 58.0
& 78.0 / 62.3
& 79.5 / 64.4
& 79.5 / 65.7
& 77.7 / 67.1 \\

Deezer Europe
& 48.9 / 40.7
& 53.1 / 43.9
& 55.6 / 44.9
& 57.7 / 45.3
& 60.4 / 45.8 \\

Coauthor Physics
& 75.7 / 62.1
& 79.6 / 65.2
& 80.5 / 66.6
& 80.0 / 67.7
& 77.7 / 68.9 \\

GitHub Social
& 69.3 / 46.2
& 72.9 / 49.1
& 74.2 / 50.8
& 74.8 / 51.9
& 74.0 / 53.0 \\

OGBN-arXiv
& 27.8 / 14.7
& 28.6 / 15.3
& 28.6 / 15.7
& 28.6 / 16.2
& 28.3 / 16.8 \\

\bottomrule
\end{tabular}
\end{table*}

Together with the three datasets reported above, this analysis covers all 10 datasets. \mbs{} remains ahead of $\ell_2$-Hard at every tested perturbation level. The results also show that underestimating the target scale is generally more harmful than overestimating it.

\begin{remark}[Empty-ball degeneracy]
Recall $\hat\theta := \hat k + 0.5$ (Section~\ref{sec:algs}). If $\hat\theta \le |S|$, every seed lies at distance $0$, so $N^S_{\le}(0)=|S|\ge\hat\theta$ while $N^S_{<}(0)=0<\hat\theta$, making $t^\star=0$ optimal and the strict seed-set ball $B(0)=\emptyset$, giving $F_1=0$ regardless of separation. Enforcing $\hat\theta > |S|$ avoids it.
\end{remark}

\section{General strength-regularized objectives}
\label{app:general-objective}

The main paper introduces the prior-regularized $\ell_2$ flow--strength objective of Problem~\ref{prob:prd}, in which the per-edge diffusion strengths are optimized jointly with the flow and regularized by a prior. This appendix places that objective in a broader family. Eliminating the strength variables turns the joint problem into a flow-only problem;%
\footnote{Recall from Section~\ref{sub-sec:joint} that each strength variable has the interpretation of an electrical conductance.}  in the case used in the paper, the reduced problem is weighted by $\ell_1$, which yields shortest-path metrics and metric-ball~solutions.

\separa{Generalized objective.}
Let $G=(V,E)$ be an undirected graph with incidence matrix $\mathbf{B}\in\mathbb{R}^{m\times n}$. Consider
\[
\min_{\mathbf{f},\,\mathbf{w}\ge\mathbf{0}}\ \sum_{e\in E}\left[\frac{1}{r}\frac{|f_e|^r}{w_e^{r-1}}+\frac{\rho}{q}\left(\frac{w_e}{\widehat w_e}\right)^{q}\right], \text{ such that } \mathbf{B}^\top\mathbf{f}\le\mathbf{b},
\]
where $r>1$, $q\ge1$, $\rho>0$, and $\widehat w_e>0$ is the prior score on edge $e$. As in the main text (Section~\ref{sec:setup}), $\mathbf{b}=\mathbf{t}-\boldsymbol{\delta}$ encodes the source and sink constraints.

For $w_e>0$, the term $|f_e|^r/w_e^{r-1}$ is defined normally. At $w_e=0$, we use the convention
\[
\frac{|f_e|^r}{w_e^{r-1}}=\begin{cases}0, & f_e=0,\\[2pt]+\infty, & f_e\neq0.\end{cases}
\]

Thus, zero flow may use zero strength, while nonzero flow requires positive strength.

\separa{Eliminating the strengths.}
The constraint does not depend on $\mathbf{w}$, so for a fixed feasible flow $\mathbf{f}$ we can minimize over each $w_e$ separately. Fix an edge $e$, write $z=|f_e|$, and define
\[
\Phi_e(z)=\inf_{w_e\ge0}\left\{\frac{1}{r}\frac{z^{r}}{w_e^{r-1}}+\frac{\rho}{q}\left(\frac{w_e}{\widehat w_e}\right)^{q}\right\}.
\]

If $z=0$, the minimum is attained at $w_e=0$ and $\Phi_e(0)=0$. If~$z>0$, then $w_e=0$ has infinite cost, so the minimizer has $w_e>0$. Differentiating with respect to $w_e$ gives
\[
-\frac{r-1}{r}\frac{z^{r}}{w_e^{r}}+\rho\frac{w_e^{q-1}}{\widehat w_e^{\,q}}=0,
\]
hence
\[
w_e^\star=|f_e|^{\frac{r}{q+r-1}}\left(\frac{(r-1)\,\widehat w_e^{\,q}}{r\rho}\right)^{\frac{1}{q+r-1}}.
\]

Substituting this value back gives
\[
\Phi_e(|f_e|)=C(r,q,\rho)\,\widehat w_e^{-\frac{q(r-1)}{q+r-1}}\,|f_e|^{\frac{rq}{q+r-1}},
\]
where $C(r,q,\rho)>0$ is the same constant for every edge. Therefore, the joint problem reduces to
\[
\min_{\mathbf{f}}\ \sum_{e\in E}c_e\,|f_e|^{p}, \text{ such that } \mathbf{B}^\top\mathbf{f}\le\mathbf{b},
\]
where
\[
p=\frac{rq}{q+r-1}, \text{ and } c_e=C(r,q,\rho)\,\widehat w_e^{-\frac{q(r-1)}{q+r-1}}.
\]

Thus, the choice of strength regularizer determines both the exponent on the flow, as well as how strongly the prior affects the edge~costs.

\separa{The $\ell_1$ case.}
The main objective in the paper is recovered by setting $r=2$ and $q=1$. Then,
\[
\frac{1}{r}\frac{|f_e|^r}{w_e^{r-1}}+\frac{\rho}{q}\left(\frac{w_e}{\widehat w_e}\right)^{q}=\frac{1}{2}\frac{f_e^{2}}{w_e}+\rho\frac{w_e}{\widehat w_e},
\]
and eliminating $w_e$ gives
\[
w_e^\star=|f_e|\sqrt{\frac{\widehat w_e}{2\rho}},\text{ and } \Phi_e(|f_e|)=\sqrt{\frac{2\rho}{\widehat w_e}}\,|f_e|,
\]
so the reduced problem is exactly the weighted $\ell_1$ diffusion used in Section~\ref{subsec:l1-reduction}.

More generally, when $q=1$ we have $p(r,1)=1$ for every $r>1$; thus $q=1$ is the part of the family that gives weighted $\ell_1$ flow problems. In this case $c_e\propto\widehat w_e^{-\zeta}$ with $\zeta=\frac{r-1}{r}$. The choice $r=2$ gives $\zeta=\tfrac12$, the main objective. Larger $r$ gives a stronger dependence on the prior while still preserving the weighted $\ell_1$ form.

This dependence matters because the dual of the weighted $\ell_1$ objective $\sum_{e}c_e|f_e|$ imposes the hard constraint $|x_u-x_v|\le c_e$ on every edge $e=(u,v)$. These constraints define a shortest-path metric with edge lengths $c_e$, which is exactly the metric-ball structure of Section~\ref{sec:dual}. For $q>1$, the reduced exponent satisfies $p>1$, so the problem remains convex, but the dual no longer reduces to shortest-path constraints.

\separa{Relation to the sharpness parameter $\beta$.}
\mb{} and \mbs{} use edge lengths $c^{\mathrm{Prob}}_{uv}=\lambda\bigl(\widehat w^{\mathrm{prob}}_{uv}\bigr)^{-\beta}$, where $\lambda>0$ is the global length scale omitted as per Remark~\ref{rem:rho}. The exponent $\beta$ plays the same role as the prior exponent $\zeta$ above. Identifying $\beta=\zeta(r,q)$ gives $\beta=\frac{q(r-1)}{q+r-1}$. If all $r>1$ and $q\ge1$ are allowed, this exponent can take any positive value. Restricting to $r\ge2$ and $q\ge1$, the smallest value is $\beta=\tfrac12$, attained at $r=2,q=1$; thus $\beta=\tfrac12$ is exactly the base theoretical case of the main objective.

To also preserve the exact $\ell_1$ metric-ball structure we need $q=1$, in which case $\beta=\frac{r-1}{r}$. So for $q=1$ and $r\ge2$ the directly induced range is $\beta\in[\tfrac12,1)$, and values $\tfrac12<\beta<1$ correspond to increasing values of $r$ while remaining in the weighted $\ell_1$ family.

Our experiments also include $\beta\ge1$. These values are best viewed as additional prior sharpening: the algorithm remains a weighted $\ell_1$ metric diffusion for each fixed $\beta$, since the edge costs are fixed before the flow problem is solved. Varying $\beta$ changes the learned metric, not the metric-ball algorithm.

Equivalently, under the main $r=2,q=1$ reduction the same cost can be written using an effective prior,
\[
c^{\mathrm{eff}}_{uv}=\sqrt{\frac{2\rho}{\widehat w^{\mathrm{eff}}_{uv}}},
~\text{ and }~
\widehat w^{\mathrm{eff}}_{uv}=\frac{2\rho}{\lambda^{2}}\bigl(\widehat w^{\mathrm{prob}}_{uv}\bigr)^{2\beta}.
\]
This is the interpretation used in the hyperparameter sensitivity study: the parameter $\beta$ sharpens or flattens the prior while the underlying $\ell_1$ metric-ball algorithm remains the same.

\end{document}